\documentclass[12pt]{article}

\usepackage[utf8]{inputenc}

\usepackage{natbib}

\usepackage{amsmath, amssymb, amsfonts, amsthm, mathrsfs, bm}
\usepackage{color, float, graphicx, caption, subcaption}
\usepackage{comment}

\usepackage{mathtools}

\usepackage{hyperref}

\usepackage{setspace}
\graphicspath{{InkscapePics/}}

\newcommand{\executeiffilenewer}[3]{%
 \ifnum\pdfstrcmp{\pdffilemoddate{#1}}%
 {\pdffilemoddate{#2}}>0%
 {\immediate\write18{#3}}\fi%
}

\renewcommand{\a}{\alpha}
\renewcommand{\b}{\beta}
\renewcommand{\d}{\delta}
\newcommand{\e}{\varepsilon}
\newcommand{\g}{\gamma}

\renewcommand{\l}{\lambda}

\newcommand{\p}{\rho}
\newcommand{\s}{\sigma}

\newcommand{\D}{\Delta}

\newcommand{\E}{\mathcal{E}}

\newcommand{\R}{\mathbb{R}}
\renewcommand{\S}{\Sigma}

\newcommand{\ol}{\overline}

\newcommand{\ul}{\underline}
\newcommand{\Ex}{\mathbf{E}}

\newcommand{\td}{\tilde}

\newcommand{\Supp}{\mathrm{Supp}}

\newtheorem{lemma}{Lemma}

\newtheorem{theorem}{Theorem}
\newtheorem{proposition}{Proposition}
\newtheorem*{definition}{Definition}
\newtheorem*{corollary}{Corollary}

\newtheorem*{assumption}{Assumption}

\DeclareMathOperator*{\argmax}{arg\,max}

\allowdisplaybreaks

\begin{document}

\begin{titlepage}
\centering{\Large \textbf{TARGETED TREATMENT}}\\[.2cm]
{\Large \textbf{with CHANGEABLE TYPES}}\\[1cm]
{\large JOHN Y. ZHU}\footnote{University of Kansas, johnzhuyiran@ku.edu. I thank Sylvain Chassang and the seminar audience at Queen's University for helpful comments and discussions.}\\[.4cm]
\today\\[2cm]

\begin{abstract}
\noindent{}I study how to target treatment in a population where each subject has a changeable type and the type-contingent payoffs under no treatment and treatment are comonotonic. Given a limited supply of treatment, a policy conditions a subject's treatment probability on the subject's type and the overall type distribution. After a policy is announced but before it is implemented, each subject can change their type at some cost. I characterize the worst-case optimal policy when type-changing costs are unknown. It differs from the greedy policy, which targets the types who benefit the most from treatment.

The greedy policy is optimal when types are fixed---i.e., type-changing costs are prohibitive---which is the benchmark case in targeted treatment. But the greedy policy's worst-case performance guarantee is 0. By contrast, the worst-case optimal policy, designed to guard against non-prohibitive type-changing costs, still guarantees $\frac{3}{4}$ of the greedy policy's optimal surplus in the benchmark case of fixed types.

\end{abstract}
\begin{flushleft}
\end{flushleft}
\end{titlepage}
\newpage
\setcounter{page}{1}


\section{Introduction}

Recent advances in machine learning and econometrics have made estimating heterogeneous treatment effects tractable and theoretically grounded \citep{chernozhukov2018double, wager2018estimation, kunzel2019metalearners}. This transforms policy design from a blanket treat/not treat decision to a choice of who to treat based on observable covariates or \emph{type}.

The implicit benchmark in the targeted treatment literature is that types are fixed \citep{bhattacharya2012inferring, kitagawa2018should, athey2025machine}. In this case the optimal policy is what I refer to as the \emph{greedy policy}: Beginning with the type that has the largest treatment effect, treat everyone until the supply of treatment is exhausted or all types with positive treatment effects have been treated.

However, in many applications of targeted treatment, it is plausible that a subject can change their type at some cost. When a medicine is prescribed to those with certain biomarkers linked to lifestyle, a patient may exert effort to change their lifestyle. When eligibility for an early learning program is based on neighborhood, a parent may spend money to move. It is worth emphasizing that these examples are about a subject changing their observed type---e.g., adopting a new lifestyle, moving to a new neighborhood. They are not about misreporting an unobserved fixed type. When a subject changes their type, their payoffs under no treatment and treatment change as well.

To see how the greedy policy performs when types are changeable, let us work through an example. Imagine there is a population of subjects with unit mass and the supply of treatment is $\frac{3}{4}$. Each subject has either an $i$nactive or $a$ctive lifestyle, which is their type. Without treatment, inactives have (expected) payoff $y_0(i) = 0$, while actives have payoff $y_0(a) = \frac{3}{4}$. Treatment improves everyone's payoff to $y_1(i) = y_1(a) = 1$. Thus, inactives have treatment effect 1, while actives have treatment effect $\frac{1}{4}$. Assume the ex ante type distribution, $\mu_0 = (0, 1)$, consists only of actives. 

A treatment \emph{rule} is a pair of treatment probabilities, one for each type. A treatment \emph{policy} specifies, for every type distribution, a rule satisfying the supply constraint. For example, given an arbitrary type distribution $\mu = (\mu(i), \mu(a))$, the greedy policy specifies the rule
\begin{align*}
\left(\frac{\frac{3}{4}}{\mu(i)}, 0 \right) \ \mbox{if $\mu(i) \geq \frac{3}{4}$\ \ \ \ \ and }\ \ \ \ \left(1, \frac{\frac{3}{4} - \mu(i)}{\mu(a)}\right) \ \mbox{if $\mu(i) < \frac{3}{4}$.}
\end{align*}

Let us begin by evaluating the greedy policy's performance when types are fixed---i.e., when it is too costly for anyone to change their type. In this case, everyone is active, the greedy policy specifies the rule $(1, \frac{3}{4})$, and the total payoff is $\left[\frac{3}{4}y_1(a) + \frac{1}{4} y_0(a)\right] = \frac{15}{16}$. The total payoff from no treatment is $y_0(a) = \frac{3}{4}$. Thus, when types are fixed, the greedy policy's surplus is $\frac{3}{16}$.

What if, instead, it costs only $\e > 0$ for actives to become inactive, while inactives still find it too costly to become active? Under the greedy policy, if there are any actives, then they receive a strictly lower payoff compared to inactives. Therefore, as $\e$ goes to zero, the greedy policy induces all subjects to become inactive. The specified rule converges to $(\frac{3}{4}, 0)$, and the total payoff drops to $\left[\frac{3}{4}y_1(i) + \frac{1}{4} y_0(i)\right] = \frac{3}{4}$. By contrast, no subject wants to change their type under no treatment. So the total payoff from no treatment is still $y_0(a) = \frac{3}{4}$. As a result, the greedy policy's surplus drops to 0 in the limit.

The weakness of the greedy policy is that it makes becoming inactive appealing. A natural alternative is the policy that favors treating inactives as much as possible, but without making them better off than actives. Call this the \emph{comonotone policy} since, under it, actives are weakly better off than inactives, just like under no treatment and treatment. The comonotone policy equalizes payoffs across types while exhausting the treatment supply. Given an arbitrary type distribution $\mu$, the comonotone policy delivers payoff $\ol{y}(\mu) = \frac{\frac{3}{4} + 3 \mu(a)}{1 + 3 \mu(a)}$ to both types, by specifying rule $\left(\ol{y}(\mu), 4\ol{y}(\mu) - 3 \right)$.

When inactives find it too costly to become active, no subject changes their type under the comonotone policy. This implies that in the highlighted limit case above, where the greedy policy's surplus is 0, the comonotone policy's surplus remains at its level when types are fixed, $\ol{y}(\mu_0) - y_0(a) = \frac{3}{16}$. Notice that this is also the greedy policy's surplus when types are fixed. Intuitively, since there are no inactives ex ante, the constraint on payoffs across types imposed by the comonotone policy has no bite.

In fact, the comonotone policy and the highlighted limit case form a saddle point. The comonotone policy maximizes surplus given that case and that case minimizes surplus given the comonotone policy. Thus, the comonotone policy is worst-case optimal across all distributions of cost functions over the population of subjects.

More generally, suppose the type space is some set $X$ and the type-contingent payoff profiles $y_0, y_1 : X \rightarrow \R$ under no treatment and treatment are comonotonic. Comonotonicity is an intuitive condition that means subjects who expect to be better off under no treatment (treatment) also expect to be weakly better off under treatment (no treatment). The comonotone policy naturally generalizes to this setting: Let us say a rule is comonotone if its type-contingent payoff profile is comonotonic with $y_0$ and $y_1$. The comonotone policy selects, for each type distribution, the comonotone rule that maximizes total payoff while satisfying the supply constraint. In this general setting, Theorem \ref{optimal} states the comonotone policy is worst-case optimal.

Most papers on worst-case optimal mechanism design or contracting build toward this point, when the worst-case optimization problem is solved. However, if our goal is to convince policymakers to adopt the comonotone policy, we must go further.

Institutional inertia strongly favors the greedy policy. Let's say policymakers are willing to entertain worst-case performance. Even so, if the greedy policy always has good, but not necessarily optimal, worst-case performance, there will not be enough momentum for a policy overhaul. Moreover, while optimal worst-case performance is attractive, many policymakers likely view the case where types are fixed as the benchmark. For the comonotone policy to gain traction with such policymakers, it cannot have poor benchmark-case performance.

Therefore, we seek to establish two more results in addition to Theorem \ref{optimal}:
\begin{itemize}
  \item The greedy policy has a poor worst-case performance guarantee.
  \item The comonotone policy has a good benchmark-case performance guarantee.
\end{itemize}

With these goals in mind, let us revisit our example. Our analysis implies that the greedy policy's worst-case surplus is 0. Since the comonotone policy's worst-case surplus is positive, the greedy policy's worst-case performance guarantee is 0. Theorem \ref{greedy_worst_case} expands on this result: Given any limited supply of treatment, there exist targeted treatment problems in which the comonotone policy's worst-case surplus is positive but the greedy policy's worst-case surplus is 0.

In our example, we found that the comonotone policy's benchmark-case surplus equals the greedy policy's benchmark-case surplus, $\frac{3}{16}$. While this is exceptional, it turns out that when treatment supply is $\frac{3}{4}$ (as in our example), the comonotone policy \emph{always} captures at least $\frac{8}{9}$ of the greedy policy's benchmark-case surplus---across all type spaces $X$, comonotonic $y_0$ and $y_1$, and ex ante type distributions $\mu_0$.

\begin{figure}[t]
    \centering\hspace{-25pt}
    \scalebox{.65}{\includegraphics{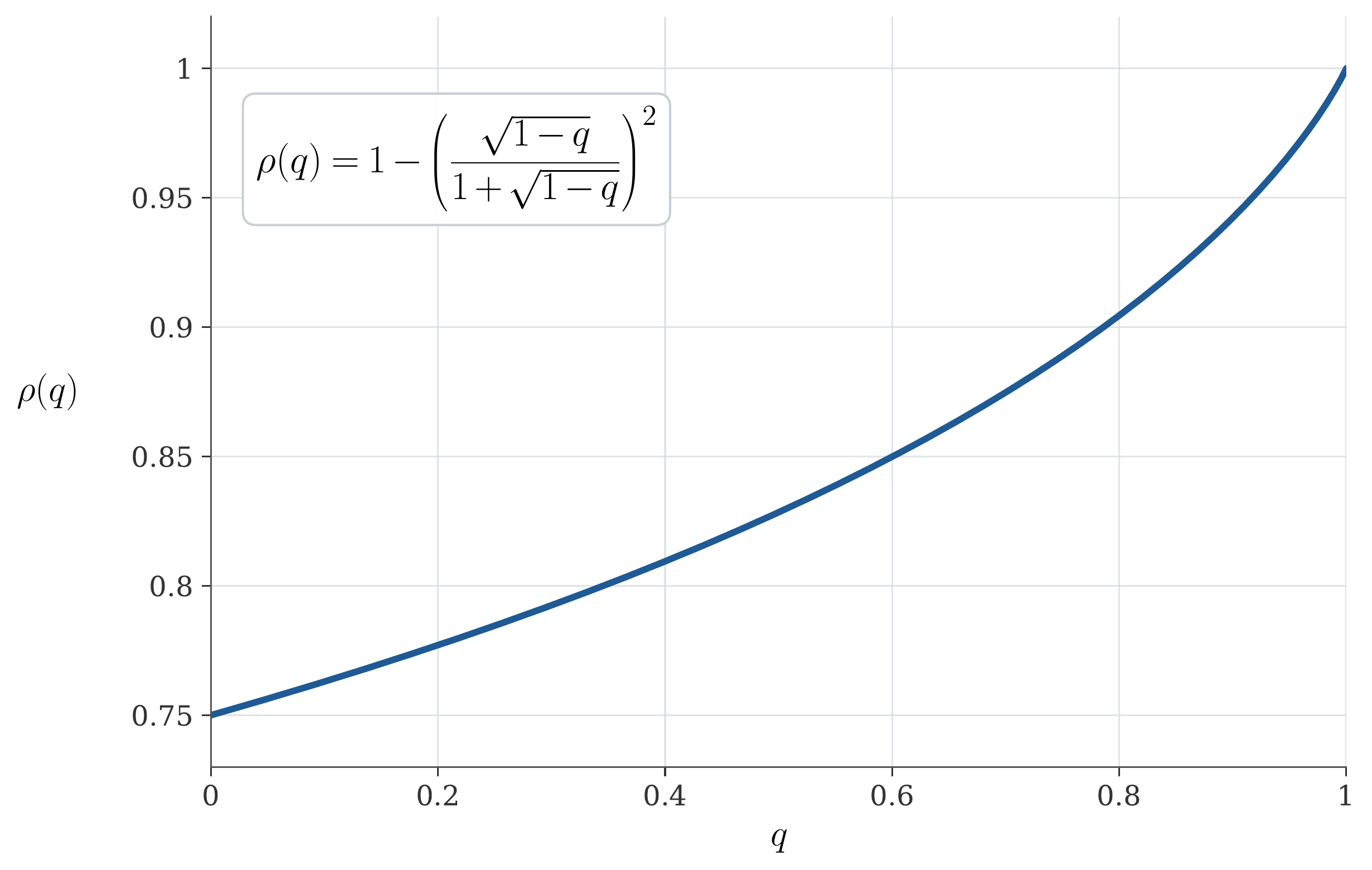}}
    \caption{}
    \label{fig: rho}
\end{figure}

More generally, Theorem \ref{prohibitive} states that, when the fraction of subjects who can be treated is $q > 0$, the comonotone policy always captures at least a fraction $\p(q)$ of the greedy policy's benchmark-case surplus, where
\begin{align*}
\p(q) =1 - \left(\frac{\sqrt{1-q}}{1+\sqrt{1-q}}\right)^2.
\end{align*}
The lower bound $\p(q)$ is tight. Figure \ref{fig: rho} depicts $\p(q)$, which is strictly increasing and convex. Since $\lim_{q \rightarrow 0} \p(q) = \frac{3}{4}$, the comonotone policy's benchmark-case performance guarantee is $\frac{3}{4}$.

Together, Theorems \ref{optimal}, \ref{greedy_worst_case}, and \ref{prohibitive} provide a robust rationale for adopting the comonotone policy in targeted treatment problems when the payoff profiles under no treatment and treatment are comonotonic and types are changeable at some cost.

\subsection{Related Literature}

\subsubsection{Manipulating Features versus Changing Types}

My work concerns changing types in targeted treatment. A related ``strategic classification" literature concerns manipulating features in classification tasks.

A canonical example of strategic classification is the following model of college admissions: Students can be of high or low quality $y$; a test score $x$ is informative of quality; and students have varying degrees of access to test-prep services that boost test scores while leaving quality unaffected. The college cannot observe quality $y$ and makes accept-reject decisions based on observed test score $x$.

A few characteristics of this college admissions example are common to most models of strategic classification:
\begin{enumerate}
  \item The causal structure is unobserved $y$ $\rightarrow$ observed $x$: Unobserved quality determines the distribution of the observed test score.
  \item Preferences are misaligned: The college only wants to accept high-quality students while all students want to be accepted.
  \item Manipulating $x$ does not affect $y$: Test-prep boosts test score but leaves quality unchanged.
\end{enumerate}

These characteristics differ from those that define the targeted treatment problem studied in my paper:
\begin{enumerate}
  \item The causal structure is observed $x$ $\rightarrow$ unobserved $(Y_0, Y_1)$: A subject's observed lifestyle determines the distribution of their potential outcomes under no treatment and treatment. Since potential outcomes are unobserved, treatment decisions are based on their expectations, $y_0(x) := \Ex_x Y_0$ and $y_1(x) := \Ex_x Y_1$.
  \item Preferences are aligned: Were it not for the supply constraint, the policymaker would treat a subject if and only if they expect to benefit from treatment.
  \item Changing $x$ affects $(Y_0, Y_1)$: A change in lifestyle changes the distribution of the potential outcomes under no treatment and treatment.
\end{enumerate}

In strategic classification, perfect classification is feasible in some special cases despite feature manipulation: If higher $y$ is mapped deterministically to weakly higher $x$, and subjects with higher $y$ can boost their $x$ at strictly lower cost, then we are in the classic signaling setting of \citet{spence1973job}. Perfect classification occurs in the fully separating equilibrium.

In general, optimal classification is imperfect because $y$ maps stochastically to $x$ \citep{hardt2016strategic} and even subjects with the same $y$ can have differing abilities to manipulate $x$ \citep{dong2018strategic}. In these settings, papers typically take two approaches to optimal classification: In the Stackelberg approach, the decision maker commits to a classification rule and the subjects best-respond. In the equilibrium approach, the classification rule and the joint distribution of $y$ and manipulated $x$ are best-responses to each other. In comparing the two approaches, \citet{perdomo2020performative} derive conditions for when there is little benefit to commitment, whereas \citet{frankel2022improving} find that decision makers often benefit from committing to underutilize the informational content of manipulable $x$.

Additional work has layered information design on top of strategic classification: Instead of directly observing a subject's manipulated $x$, the decision maker designs a signal mapping the manipulated $x$ to some signal space. Classification is then based on the observed signal \citep{ball2025scoring}. The information design approach affords the decision maker some degree of commitment power, and can be viewed as lying between the Stackelberg and equilibrium approaches described in the previous paragraph. \citet{perez2022test} find that the optimal signal may induce productive falsification, where high-quality types manipulate upwards to separate from lower types, similar to what happens in signaling equilibria.

In \citet{eliaz2019model}, preferences are aligned but subjects still manipulate $x$ to counteract imperfections in the classification algorithm. \citet{kleinberg2020classifiers} and \citet{liu2022strategic} consider classification with changeable $y$ instead of manipulable $x$. Modifying the college admissions example, test scores cannot be manipulated and a student can invest to improve their quality. This is the same setup that appears in Arrovian models of statistical discrimination \citep{arrow1973theory, coate1993will}. It is also isomorphic to standard principal-agent contracting models. Unobserved quality corresponds to hidden effort level, and observed test score corresponds to contractible output.

\citet{sahoo2025policy} and \citet{munro2025treatment} consider type manipulation in targeted treatment---when a subject manipulates their type from $x$ to some $\hat{x}$, their payoffs under no treatment and treatment remain at $(y_0(x), y_1(x))$. \citet{chassang2012selective} consider a targeted treatment problem in which a subject who is allocated treatment experiences the payoff from treatment only if they exert effort to use the treatment.

\subsubsection{Robustness}

My paper also relates to the literature on robust treatment choice \citep{manski2004statistical}, which applies statistical decision theory to a policymaker who must choose a treatment rule using sample data \citep{stoye2009minimax, hirano2009asymptotics, kitagawa2018should} or data that only partially identify treatment effects \citep{manski2000identification, stoye2012minimax, christensenoptimal}. There, the policymaker does not know treatment effects, and robustness means performing well across all distributions of treatment effects consistent with the data. The dominant robustness criterion is minimax regret, in part because maximin welfare is ``ultra-pessimistic'': It typically selects no-data rules that preserve the status quo regardless of the evidence \citep{savage1951theory, montiel2026decision}. Types are assumed to be fixed.

My setting is complementary. Treatment effects conditional on type are known, and the uncertainty concerns how subjects change their types in response to the policy. Because the adversary controls behavior rather than payoffs, maximin does not trivialize the problem: The worst-case optimal comonotone policy makes use of the information in $(y_0, y_1)$.

There is also a literature on the robust design of mechanisms and contracts that models the designer as unable to form a prior about some feature of the design environment. The lack of a prior often results in the optimal design problem being built on some notion of worst-case performance. Solving it then yields a ``robust" arrangement. See \citet{carroll2019robustness} for a recent survey. Theorem \ref{optimal}, on the worst-case optimality of the comonotone policy, situates my work in this literature.

Nevertheless, my work differs from this literature in notable ways. A common motivation of the robust design literature is to rationalize simple real-life arrangements that are hard to rationalize in Bayesian settings---e.g., linear contracts \citep{carroll2015robustness}. My setting is the reverse. It is the benchmark case, in which costs are known to be prohibitive, that yields a simple real-life arrangement: the greedy policy. And rather than rationalize it, I am trying to convince policymakers to adopt a novel, but more complex, robust alternative: the comonotone policy.

Recall that, to provide a robust rationale for the comonotone policy, I prove two results in addition to Theorem \ref{optimal}. Theorem \ref{greedy_worst_case} establishes that the greedy policy's worst-case performance guarantee is 0. Theorem \ref{prohibitive} establishes that the comonotone policy's benchmark-case performance guarantee is $\frac{3}{4}$. These findings relate my work to the literature on approximately optimal mechanism design. See \citet{roughgarden2019approximately} for a review. Here, again, there are notable differences between the literature and my work. That literature focuses on settings where the optimal mechanism is impractical in some sense (e.g., too computationally intensive, too informationally demanding). A typical objective is then to use a positive performance guarantee to justify or explain the use of some non-optimal but more practical mechanism. This is not an issue with the greedy policy. 

My analysis of the comonotone policy involves looking at both worst-case performance and performance in a benchmark case. In the robustness literature, there are a few approaches that also involve a benchmark case. Most of them can be viewed as ``local" versions of robustness, where one seeks an arrangement that performs well in the benchmark case and all cases sufficiently near it. See, for example, \citet{hansen2001robust}. Local robustness is often imposed when there is concern about model misspecification. For example, in targeted treatment, there are often external validity or partial identification issues. This motivates evaluating treatment policies under various joint distributions of covariates and potential outcomes near some benchmark joint distribution \citep{si2020distributionally, mo2021learning, spinisimple}.

My usage of a benchmark case is not driven by model misspecification concerns but, rather, by concerns about model overfitting. Often, there are multiple defensible ways to model a policy environment, each yielding a different optimal policy. In such situations, one should avoid ``overfitted" policies with poor performance guarantees in other models not engineered to rationalize them. Theorems \ref{greedy_worst_case} and \ref{prohibitive} can be interpreted as saying the greedy policy is overfitted compared to the comonotone policy. In related work, \citet{anunrojwong2024best} consider a canonical monopolist seller problem and study overfitting to various robustness criteria. They find that many of the robust selling mechanisms appearing in the literature are overfitted.

\section{Model}\label{model}

\textit{Parameters.}
There is a unit mass of infinitesimal subjects. Each subject has an observable type $x$ belonging to a non-empty finite set $X$. Let $\D(X)$ denote the set of all distributions over $X$. There is an ex ante type distribution $\mu_0 \in \D(X)$ and a supply of treatment $q \in (0, 1]$. Let $y_0, y_1 : X \rightarrow \R$ denote the type-contingent (expected) payoff profiles under no treatment and treatment. The tuple $(q, X, \mu_0, y_0, y_1)$ fully parameterizes the model.

Let $\d = y_1 - y_0 : X \rightarrow \R$ denote the profile of treatment effects. Assume $\d(x) > 0$ for all $x \in X$. Assuming that all treatment effects are positive simplifies the analysis but is not crucial.

\begin{assumption}\label{comonotonic}
The payoff profiles under no treatment and treatment are comonotonic: There do not exist $x, x' \in X$ such that $y_0(x') > y_0(x)$ but $y_1(x') < y_1(x)$.
\end{assumption}
In Section \ref{limits_payoff} we explore models that do not have comonotonic $y_0$ and $y_1$.
\\
\\
\textit{Cost Functions, Populations, and Strategy Profiles.}
A cost function for changing types is a quasimetric $c$ on $X$---that is, $c(x, x') \geq 0$ with equality holding if and only if $x = x'$, and $c$ satisfies the triangle inequality.\footnote{Alternatively, we could allow free type changes. The intuition behind our analysis would not change, but statements of formal results would be messier.} Let $C$ denote the set of all cost functions. Each subject is endowed with an ex ante type and a cost function. A population is a $\pi \in \D(X \times C)$ whose marginal over $X$ is $\mu_0$. Given $\pi$, a strategy profile is a $\s \in \D(X \times C \times X)$ whose marginal over $X \times C$ is $\pi$.
\\
\\
\textit{Rules, Payoff Profiles, and Policies.}
A rule $r : X \rightarrow [0, 1]$ specifies, for each type $x$, a treatment probability $r(x)$. Given a rule $r$, its payoff profile is $y_r = y_0 + r \d$. A rule $r$ is feasible under $\mu$ if $\int r d\mu \leq q$. A policy $p$ specifies, for each $\mu$, a non-empty set $p(\mu)$ of rules that are feasible under $\mu$.
\\
\\
\textit{Equilibria.}
An equilibrium of a policy $p$ given a population $\pi$ consists of a rule $r^*$ and a strategy profile $\s^*$ such that
\begin{itemize}
  \item $r^* \in p(\mu^*)$, where $\mu^*$ is the corresponding equilibrium type distribution satisfying $\mu^*(x') = \int_{X\times C} d \s^*(x, c, x')$ for all $x' \in X$, and
  \item the strategy profile involves all subjects best-responding to the rule, $\s^*(\{(x, c, x') \in X \times C \times X\ \vert\ y_{r^*}(x') - c(x, x') \geq y_{r^*}(x'') - c(x, x'')\ \forall x'' \in X\}) = 1$.
\end{itemize}
Let $\E(p, \pi)$ denote the set of equilibria of policy $p$ given population $\pi$.
\\
\\
\textit{Total Payoffs, Values, and Worst-Case Optimality.}
The total payoff of a rule $r$ under a type distribution $\mu$ is $\int y_r d\mu$. Define the total payoff of $r$ under a strategy profile $\s$ to be the total payoff of $r$ under the ex post type distribution generated by $\s$,
\begin{align}\label{total_payoff}
\int_{X \times C \times X} y_r(x') d \s(x, c, x').
\end{align}
If the set of equilibria of a policy $p$ given a population $\pi$ is non-empty then define the value of $p$ given $\pi$ to be
\begin{align*}
V(p, \pi) = \inf_{(r^*, \s^*) \in \E(p, \pi)} \int_{X \times C \times X} y_{r^*}(x') d \s^*(x, c, x').
\end{align*}
A policy $p$ is admissible if $\E(p, \pi) \neq \emptyset$ for all populations $\pi$. The worst-case value of an admissible $p$ is
\begin{align*}
V(p) = \inf_{\mbox{\scriptsize population } \pi} V(p, \pi).
\end{align*}
A policy $p^*$ is worst-case optimal if it is admissible and $V(p^*) \geq V(p)$ for all admissible $p$.
\\
\\
Notice that \eqref{total_payoff} does not factor in the cost $c(x, x')$ of changing from type $x$ to type $x'$. If the policymaker is a utilitarian social planner, it may seem strange, at first, to ignore type-changing costs when evaluating a policy. In fact, not including these costs may be the more natural assumption in a number of circumstances:

1. Type-changing costs could represent utility transfers to members of society outside the model---e.g., hiring a trainer to change lifestyle, paying a moving company to change neighborhoods.

2. Type-changing costs could be private while the payoffs from no treatment and treatment could have externalities. Suppose that, when a subject's payoff is $y$, the payoff to society is $\frac{1}{\b} y$ for some $\b \in (0, 1)$. Then, from the perspective of the policymaker, type-changing costs should be discounted relative to payoffs by a factor $\b$. Not including type-changing costs can be viewed as an approximation of settings where payoffs have significant externalities. For example, suppose a targeted treatment policy favors treating those who do not smoke and this induces some smokers to quit tobacco. It could be sensible to not factor in the effort exerted by smokers to change to non-smokers when evaluating the policy.

3. Type-changing costs could be paid up front while the payoffs from no treatment and treatment could accrue later. Suppose payoffs are constant flows with infinite horizon. If the policymaker is more patient than the subjects, then, again, type-changing costs should be discounted relative to payoffs. In the limit, as the policymaker becomes perfectly patient, type-changing costs are fully discounted. 

In Section \ref{limits_cost} we explore policy design when type-changing costs are factored in.

\section{Results}\label{results}

Since $y_0$ and $y_1$ are comonotonic, it is without loss of generality to assume from now on that $X = \{1, 2, \ldots \vert X \vert\}$ and $y_0, y_1$ are weakly increasing.

\begin{definition}
A comonotone rule is a rule whose payoff profile is weakly increasing.
\end{definition}

Let $\mu \in \D(X)$. The set of comonotone rules that are feasible under $\mu$ is non-empty and compact. So $\argmax_{\mbox{\scriptsize comonotone rule } r, \int r d \mu \leq q} \int y_r d\mu$ is non-empty.
\begin{definition}
The comonotone policy $p^{comonotone}$ satisfies
\begin{align*}
p^{comonotone}(\mu) = \argmax_{\mbox{\scriptsize comonotone rule } r, \int r d \mu \leq q} \int y_r d \mu \ \ \ \ \  \forall \mu \in \D(X).
\end{align*}
\end{definition}

\begin{theorem}\label{optimal}
The comonotone policy is worst-case optimal. The maximum worst-case value is $\max_{\mbox{\scriptsize comonotone rule } r, \int r d\mu_0 \leq q} \int y_r d\mu_0$.
\end{theorem}

Refer to the policy that treats everyone with zero probability at all type distributions as no treatment. It is an admissible policy with worst-case value $\int y_0 d\mu_0$. Define the worst-case surplus of an admissible policy to be the difference between its worst-case value and that of no treatment. Since each subject in an equilibrium gets at least $y_0$ evaluated at their ex ante type, the worst-case surplus of any admissible policy is nonnegative.

Theorem \ref{optimal} implies that the maximum worst-case surplus, which is also the worst-case surplus of the comonotone policy, is
\begin{align*}
S^{comonotone} = \max_{\mbox{\scriptsize comonotone rule } r, \int r d\mu_0 \leq q} \int r \d d\mu_0.
\end{align*}

\begin{definition}
A rule $r$ is greedy if $r(x) > 0$ and $\d(x') > \d(x)$ imply $r(x') = 1$. The greedy policy $p^{greedy}$ satisfies
\begin{align*}
p^{greedy}(\mu) = \argmax_{\mbox{\scriptsize greedy rule } r, \int r d\mu \leq q} \int y_r d\mu \ \ \ \ \  \forall \mu \in \D(X).
\end{align*}
\end{definition}

The greedy policy is upper hemi-continuous and its set values are all contractible and compact. By Lemma \ref{eq_existence} in the appendix, the greedy policy is admissible.

\begin{theorem}\label{greedy_worst_case}
Given $q < 1$, there exist $(X, \mu_0, y_0, y_1)$ such that the greedy policy's worst-case surplus is 0 while the comonotone policy's worst-case surplus is positive.
\end{theorem}

Theorem \ref{greedy_worst_case} implies that the greedy policy's worst-case performance guarantee is 0. But the greedy policy is optimal when types are fixed.

Let us say the cost to change from type $x$ to $x'$ is prohibitive if it exceeds $y_1(x') - y_0(x)$. Let us say a cost function $c$ is prohibitive if $c(x, x')$ is prohibitive for all $x' \neq x$. If $\pi$ is a population in which everyone has a prohibitive cost function then, for any policy $p$, $\E(p, \pi) \neq \emptyset$ and the unique equilibrium strategy profile is the one in which no one changes their type. In this case, the value of $p$ given $\pi$ is equal to
\begin{align*}
V^{fixed}(p) = \inf_{r \in p(\mu_0)} \int y_r d\mu_0,
\end{align*}
which does not depend on the population (conditional on everyone having a prohibitive cost function). We refer to $V^{fixed}(p)$ as the value of $p$ when types are fixed.

\begin{proposition}\label{greedy_prohibitive}
The greedy policy is optimal when types are fixed: For all policies $p$,
\begin{align*}
V^{fixed}(p^{greedy}) \geq V^{fixed}(p).
\end{align*}
\end{proposition}

\begin{proof}
Given any policy $p$, $V^{fixed}(p) = \inf_{r \in p(\mu_0)} \int y_r d\mu_0 \leq \max_{\mbox{\scriptsize rule } r, \int r d\mu_0 \leq q} \int y_r d\mu_0 = \max_{\mbox{\scriptsize greedy rule } r, \int r d\mu_0 \leq q} \int y_r d\mu_0 = V^{fixed}(p^{greedy})$. 
\end{proof}

Define the surplus of a policy, when types are fixed, to be the difference between the value of the policy and that of no treatment, when types are fixed.

The comonotone policy's surplus, when types are fixed, is the same as its worst-case surplus, $S^{comonotone}$. The greedy policy's surplus, when types are fixed, is
\begin{align*}
S^{greedy} = \max_{\mbox{\scriptsize greedy rule } r, \int r d\mu_0 \leq q} \int r \d d\mu_0 = \max_{\mbox{\scriptsize rule } r, \int r d\mu_0 \leq q} \int r \d d\mu_0 \geq S^{comonotone}.
\end{align*}

\begin{lemma}\label{rho}
The function $\p(z) =1 - \left(\frac{\sqrt{1-z}}{1+\sqrt{1-z}}\right)^2$ is strictly increasing and convex over $[0, 1]$, with $\p(0) = \frac{3}{4}$ and $\p(1) = 1$.
\end{lemma}

\begin{proof}
Set $s = \sqrt{1 - z}$, so that $\p(z) =1 - \left( \frac{s}{1 + s} \right)^2$ and $z = 1 - s^2$. Since $\frac{d \p}{ds} = - \frac{2s}{(1+s)^3}$ and $\frac{dz}{ds} = - 2s$, the chain rule implies $\frac{d\p}{dz} = \frac{d\p/ds}{dz/ds} = \frac{1}{(1+s)^3} = \frac{1}{\left(1+\sqrt{1-z}\right)^3}$, which is positive and strictly increasing over $(0, 1)$.
\end{proof}

\begin{theorem}\label{prohibitive}
When types are fixed, the comonotone policy captures at least a fraction $\p(q)$ of the greedy policy's optimal surplus:
\begin{align*}
S^{comonotone} \geq \p(q) S^{greedy}.
\end{align*}
The lower bound is tight.
\end{theorem}

Since $\p(q) > \frac{3}{4}$ for all $q \in (0, 1]$ and $\lim_{q \rightarrow 0} \p(q) = \frac{3}{4}$, Theorem \ref{prohibitive} implies that the comonotone policy's performance guarantee in the benchmark case of fixed types is $\frac{3}{4}$.

\section{Proofs and Discussions of the Theorems}\label{proofs}

\subsection{Proof of Theorem \ref{optimal}}\label{proof_1}

The worst-case optimality of the comonotone policy hinges on the following result:

\begin{lemma}\label{monotone}
Let $\mu, \mu' \in \D(X)$. Suppose $\mu'$ first-order stochastic dominates $\mu$. Then
\begin{align*}
\max_{\mbox{\scriptsize comonotone rule } r', \int r' d \mu' \leq q} \int y_{r'} d \mu' \geq \max_{\mbox{\scriptsize comonotone rule } r, \int r d \mu \leq q} \int y_r d \mu.
\end{align*}
\end{lemma}

\begin{proof}
See the appendix.
\end{proof}

To get a sense of why Lemma \ref{monotone} is true, let us consider a special case. Suppose $\mu'$ coincides with $\mu$, except that a mass of subjects of one type has been moved to the next type up. Formally, there is a type $x^* < \vert X \vert$ and an $\e \in (0, \mu(x^*)]$ such that $\mu'(x^*) = \mu(x^*) - \e$, $\mu'(x^*+1) = \mu(x^*+1) + \e$, and $\mu'(x) = \mu(x)$ for all $x \in X - \{x^*, x^*+1\}$. When $\mu'$ first-order stochastic dominates $\mu$ in this way, let us say that $\mu'$ \emph{step-dominates} $\mu$.

Let $r$ be a comonotone rule that is feasible under $\mu$. First, suppose $r(x^*) \geq r(x^*+1)$. Then $r$ is also feasible under $\mu'$: Relative to $\mu$, every subject is treated with the same probability under $\mu'$, except for a mass $\e$ of subjects who are now treated with a weakly smaller probability, $r(x^*+1) \leq r(x^*)$. Also, the total payoff of $r$ is weakly larger under $\mu'$ than under $\mu$: Relative to $\mu$, every subject receives the same payoff under $\mu'$, except for a mass $\e$ of subjects who now receive a weakly higher payoff since $r$ is a comonotone rule.

Next, suppose $r(x^*) < r(x^*+1)$. This case is a little trickier because when the $\e$ mass of subjects with type $x^*$ is moved to $x^*+1$ to create $\mu'$, $r$ may cease to be feasible. To restore feasibility, let us lower the treatment probability for type $x^*+1$ from $r(x^*+1)$ to
\begin{align}\label{lower_prob}
\frac{\e}{\mu(x^*+1) + \e} r(x^*) + \frac{\mu(x^*+1)}{\mu(x^*+1) + \e} r(x^*+1),
\end{align}
while keeping the treatment probabilities for the other types unchanged. Call this new rule $r'$.

Intuitively, one can think of $r'$ as follows: Start with the rule $r$ that is feasible under type distribution $\mu$. Now move a mass $\e$ of type $x^*$ subjects to $x^*+1$. However, instead of letting these subjects inherit the higher treatment probability $r(x^*+1) > r(x^*)$, have them continue to be treated with probability $r(x^*)$. Under this arrangement, every subject's treatment probability is unchanged moving from $\mu$ to $\mu'$. Moreover, the expected treatment probability for type $x^*+1$ subjects is, by construction, $r'(x^*+1)$. Thus, the quantity of treatment used by $r'$ under $\mu'$ is equal to that used by the arrangement, which is equal to that used by $r$ under $\mu$. So $r'$ is feasible under $\mu'$.

Also, the total payoff of the arrangement described in the previous paragraph is weakly higher than the total payoff of $r$ under $\mu$: Every subject's treatment probability is unchanged but an $\e$ mass of subjects has increased their type from $x^*$ to $x^*+1$. Holding a subject's treatment probability fixed but increasing their type increases their payoff. Thus, the total payoff of $r'$ under $\mu'$, which is equal to the total payoff of the arrangement, is weakly larger than the total payoff of $r$ under $\mu$.

With Lemma \ref{monotone} in hand, we are now ready to show that the comonotone policy is worst-case optimal.

Since the comonotone policy is upper hemi-continuous and its set values are all convex and compact, Lemma \ref{eq_existence} implies the comonotone policy is admissible.

Since the comonotone policy only allows comonotone rules, any equilibrium type distribution first-order stochastic dominates $\mu_0$. Lemma \ref{monotone} then implies the worst-case value of the comonotone policy must be at least $\max_{\mbox{\scriptsize comonotone rule } r, \int r d \mu_0 \leq q} \int y_r d \mu_0$.

To complete the argument, it suffices to argue that the worst-case value of any admissible policy is at most $\max_{\mbox{\scriptsize comonotone rule } r, \int r d \mu_0 \leq q} \int y_r d \mu_0$.

Consider a population in which every subject finds it too costly to increase their type but can lower their type at a small cost $\e > 0$. Given such a population and an admissible policy $p$, any equilibrium type distribution $\mu^*$ is first-order stochastic dominated by $\mu_0$. Moreover, in the limit as $\e \rightarrow 0$, we can assume the corresponding equilibrium rule $r^*$ is comonotone. To see why, suppose there is a pair $x < x'$ such that $y_{r^*}(x) > y_{r^*}(x')$. Consider an arbitrary subject with some ex ante type $x_0$ and cost function $c$. The triangle inequality implies $c(x_0, x) \leq c(x_0, x') + c(x', x) = c(x_0, x') + \e$. If $\e$ is sufficiently small, then the subject is strictly better off changing to type $x$ than to type $x'$, which means $\mu^*(x') = 0$. In this case, we can increase $r^*(x')$ so that $y_{r^*}(x) = y_{r^*}(x')$, and the resulting rule is still feasible under $\mu^*$.

By definition, the worst-case value of $p$ is at most $\int y_{r^*}d\mu^*$. Since $\mu^*$ is first-order stochastic dominated by $\mu_0$ and $r^*$ is comonotone and feasible under $\mu^*$, Lemma \ref{monotone} implies $\int y_{r^*} d\mu^* \leq \max_{\mbox{\scriptsize comonotone rule } r, \int r d \mu_0 \leq q} \int y_r d \mu_0$.

See the appendix for a formal proof of Theorem \ref{optimal} based on this argument.

\subsection{The Structure of the Comonotone Policy}\label{structure}

The structure of the comonotone policy obviously depends on the type space $X$ and the payoff profiles $y_0, y_1$ under no treatment and treatment. However, it does not depend on the ex ante type distribution $\mu_0$. Thus, an immediate implication of Theorem \ref{optimal} is

\begin{corollary}
There exists a worst-case optimal policy that is invariant with respect to the ex ante type distribution---namely, the comonotone policy.
\end{corollary}

Often, policymakers face repeated instances of the same targeted treatment problem, where the payoff profiles $y_0, y_1$ under no treatment and treatment remain fixed, while the ex ante type distribution may vary. This is known as \emph{covariate shift}. For example, in personalized healthcare, the link between various biomarkers and the effects of a medicine may be fixed, while the ex ante distribution of biomarkers varies across groups. Or, the relationship between neighborhood and the impact of an early learning program may be fixed, while the ex ante distribution of preschoolers by neighborhood varies across cohorts.

The corollary to Theorem \ref{optimal} implies that the comonotone policy can be used in all of these targeted treatment problems to maximize worst-case surplus. Using the same policy across problems enhances transparency and fairness (e.g., different patient groups all face the same policy), and eases the mental burden on subjects (e.g., parents do not need to understand a different policy for each of their children). This likely increases buy-in from relevant stakeholders for adopting the comonotone policy.

Another implication of the corollary is that one does not need to know the ex ante type distribution to construct a worst-case optimal policy.

In practice, the distribution of ex ante types and the expected payoffs under no treatment and treatment are not known beforehand. At best, one can try to estimate those parameters from a random sample drawn from past instances of the targeted treatment problem. When there is covariate shift, $y_0$ and $y_1$ can often still be accurately estimated with a large enough sample. However, the estimated type distribution, $\hat{\mu}$, will reflect some weighted average of past distributions of ex post types. In particular, $\hat{\mu}$ need not be close to the current ex ante type distribution $\mu_0$. Without the corollary, there would be no compelling reason for implementing the comonotone policy derived from the dataset.

Invariance with respect to the ex ante type distribution concerns the overall structure of the comonotone policy. Let us now zoom in and examine the structure of the rules specified by the comonotone policy.

Given two weakly increasing functions $f_0, f_1$ satisfying $f_0 \leq f_1$, the monotone function interval $[f_0, f_1]$ is the set of weakly increasing functions $f$ satisfying $f_0 \leq f \leq f_1$. There is a natural bijection between comonotone rules and $[y_0, y_1]$, where each comonotone rule is identified with its payoff profile.

Given an ordered subset $\{1 = x_1, x_2, \ldots x_n\} \subset X$ for some $n \geq 1$, define the \emph{facet}, $F_{\{x_1, x_2, \ldots x_n\}}$, of $[y_0, y_1]$. It consists of all $y \in [y_0, y_1]$ such that $y$ is constant on $[x_i, x_{i+1})$ for all $i = 1, 2, \ldots n$ and $y(x_i) < y(x_{i+1})$ for all $i = 1, 2, \ldots n-1$. Here, $[x_i, x_{i+1})$ is a \emph{coordinate} of the facet and $x_{n+1} = \vert X \vert + 1$. An element $y$ of the facet is said to have an \emph{interior} $[x_i, x_{i+1})$-coordinate if $y_0(x_{i+1}-1) < y(x_{i+1}-1) = y(x_i) < y_1(x_i)$. If $y$ does not have any interior coordinates, then it is said to be a \emph{corner} of the facet.

The monotone function interval $[y_0, y_1]$ is non-empty, convex, and compact, and is the disjoint union of its facets, some of which may be empty. An element $y \in [y_0, y_1]$ is an \emph{extreme point} if, whenever $y = \l y' + (1-\l) y''$ for some $\l \in (0, 1)$ and $y', y'' \in [y_0, y_1]$, then $y' = y'' = y$. The extreme points of $[y_0, y_1]$ are the corners of its facets. See \citet{yang2024monotone}.

\begin{proposition}\label{singleton}
Given any type distribution $\mu$, $p^{comonotone}(\mu)$ contains a rule whose payoff profile is the convex combination of at most two extreme points of $[y_0, y_1]$.
\end{proposition}

\begin{figure}[t]
  \centering
  \begin{subfigure}{.49\textwidth}
    \centering
    \scalebox{0.9}{%
 \executeiffilenewer{InkscapePics/extreme2.svg}{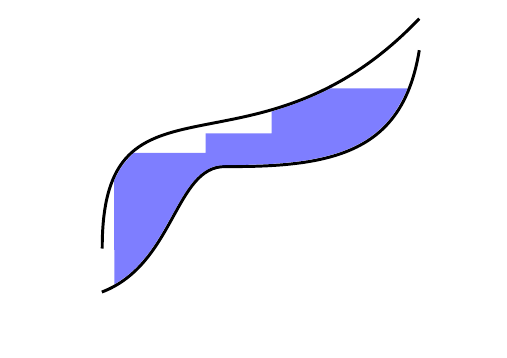}%
 {inkscape -z -D --file=InkscapePics/extreme2.svg %
 --export-pdf=InkscapePics/extreme2.pdf --export-latex}%
\begingroup%
  \makeatletter%
  \providecommand\color[2][]{%
    \errmessage{(Inkscape) Color is used for the text in Inkscape, but the package 'color.sty' is not loaded}%
    \renewcommand\color[2][]{}%
  }%
  \providecommand\transparent[1]{%
    \errmessage{(Inkscape) Transparency is used (non-zero) for the text in Inkscape, but the package 'transparent.sty' is not loaded}%
    \renewcommand\transparent[1]{}%
  }%
  \providecommand\rotatebox[2]{#2}%
  \newcommand*\fsize{\dimexpr\f@size pt\relax}%
  \newcommand*\lineheight[1]{\fontsize{\fsize}{#1\fsize}\selectfont}%
  \ifx\svgwidth\undefined%
    \setlength{\unitlength}{243.05388924bp}%
    \ifx\svgscale\undefined%
      \relax%
    \else%
      \setlength{\unitlength}{\unitlength * \real{\svgscale}}%
    \fi%
  \else%
    \setlength{\unitlength}{\svgwidth}%
  \fi%
  \global\let\svgwidth\undefined%
  \global\let\svgscale\undefined%
  \makeatother%
  \begin{picture}(1,0.70514548)%
    \lineheight{1}%
    \setlength\tabcolsep{0pt}%
    \put(0.06728913,0.32342945){\color[rgb]{0,0,0}\rotatebox{90}{\makebox(0,0)[lt]{\lineheight{1.25}\smash{\begin{tabular}[t]{l}Payoff\end{tabular}}}}}%
    \put(-0,0.04492341){\color[rgb]{0,0,0}\makebox(0,0)[lt]{\lineheight{1.25}\smash{\begin{tabular}[t]{l}Type:\end{tabular}}}}%
    \put(0.52701242,0.04562335){\color[rgb]{0,0,0}\makebox(0,0)[lt]{\lineheight{1.25}\smash{\begin{tabular}[t]{l}$X$\end{tabular}}}}%
    \put(0.84833387,0.66715236){\color[rgb]{0,0,0}\makebox(0,0)[lt]{\lineheight{1.25}\smash{\begin{tabular}[t]{l}$y_1$\end{tabular}}}}%
    \put(0.84865436,0.59443298){\color[rgb]{0,0,0}\makebox(0,0)[lt]{\lineheight{1.25}\smash{\begin{tabular}[t]{l}$y_0$\end{tabular}}}}%
    \put(0,0){\includegraphics[width=\unitlength,page=1]{extreme2.pdf}}%
  \end{picture}%
\endgroup%
}
    \caption{}
    \label{fig: extreme2}
  \end{subfigure}
  \begin{subfigure}{.49\textwidth}
    \centering
    \scalebox{0.9}{%
 \executeiffilenewer{InkscapePics/single_peaked.svg}{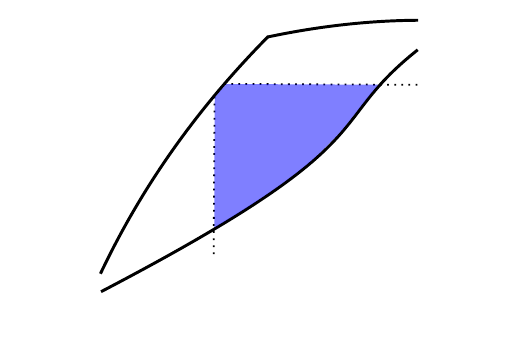}%
 {inkscape -z -D --file=InkscapePics/single_peaked.svg %
 --export-pdf=InkscapePics/single_peaked.pdf --export-latex}%
\begingroup%
  \makeatletter%
  \providecommand\color[2][]{%
    \errmessage{(Inkscape) Color is used for the text in Inkscape, but the package 'color.sty' is not loaded}%
    \renewcommand\color[2][]{}%
  }%
  \providecommand\transparent[1]{%
    \errmessage{(Inkscape) Transparency is used (non-zero) for the text in Inkscape, but the package 'transparent.sty' is not loaded}%
    \renewcommand\transparent[1]{}%
  }%
  \providecommand\rotatebox[2]{#2}%
  \newcommand*\fsize{\dimexpr\f@size pt\relax}%
  \newcommand*\lineheight[1]{\fontsize{\fsize}{#1\fsize}\selectfont}%
  \ifx\svgwidth\undefined%
    \setlength{\unitlength}{243.05386761bp}%
    \ifx\svgscale\undefined%
      \relax%
    \else%
      \setlength{\unitlength}{\unitlength * \real{\svgscale}}%
    \fi%
  \else%
    \setlength{\unitlength}{\svgwidth}%
  \fi%
  \global\let\svgwidth\undefined%
  \global\let\svgscale\undefined%
  \makeatother%
  \begin{picture}(1,0.70514554)%
    \lineheight{1}%
    \setlength\tabcolsep{0pt}%
    \put(0.06728913,0.32342948){\color[rgb]{0,0,0}\rotatebox{90}{\makebox(0,0)[lt]{\lineheight{1.25}\smash{\begin{tabular}[t]{l}Payoff\end{tabular}}}}}%
    \put(-0,0.04492341){\color[rgb]{0,0,0}\makebox(0,0)[lt]{\lineheight{1.25}\smash{\begin{tabular}[t]{l}Type:\end{tabular}}}}%
    \put(0.52701247,0.04562335){\color[rgb]{0,0,0}\makebox(0,0)[lt]{\lineheight{1.25}\smash{\begin{tabular}[t]{l}$X$\end{tabular}}}}%
    \put(0.83457299,0.52659363){\color[rgb]{0,0,0}\makebox(0,0)[lt]{\lineheight{1.25}\smash{\begin{tabular}[t]{l}$\ol{y}$\end{tabular}}}}%
    \put(0.40971994,0.16303533){\color[rgb]{0,0,0}\makebox(0,0)[lt]{\lineheight{1.25}\smash{\begin{tabular}[t]{l}$\ul{x}$\end{tabular}}}}%
    \put(0.84833394,0.66715242){\color[rgb]{0,0,0}\makebox(0,0)[lt]{\lineheight{1.25}\smash{\begin{tabular}[t]{l}$y_1$\end{tabular}}}}%
    \put(0.84865443,0.59443304){\color[rgb]{0,0,0}\makebox(0,0)[lt]{\lineheight{1.25}\smash{\begin{tabular}[t]{l}$y_0$\end{tabular}}}}%
    \put(0,0){\includegraphics[width=\unitlength,page=1]{single_peaked.pdf}}%
  \end{picture}%
\endgroup%
}
    \caption{}
    \label{fig: single_peaked}
  \end{subfigure}
  \caption{In the left panel, the blue area represents the payoff gain over no treatment of a rule whose payoff profile is the strict convex combination of two extreme points of $[y_0, y_1]$. In the right panel, treatment effects are single-peaked and the blue area represents the payoff gain over no treatment of a margin rule with extensive margin $\ul{x} < x^{peak}$.} 
\end{figure}

Figure \ref{fig: extreme2} depicts a rule whose payoff profile is the strict convex combination of two extreme points of $[y_0, y_1]$. The payoff profile is not an extreme point itself because it has a flat part that does not touch $y_0$ or $y_1$, corresponding to an interior coordinate.

\begin{proof}
Fix $\mu$ and let $r$ be a comonotone rule that is feasible under $\mu$. Suppose $y_r$ has at least two interior coordinates. If one of them has no subjects under $\mu$, then increase the value at that coordinate. Eventually one of two things must happen: The coordinate will merge with another coordinate or will cease to be interior. Either way, we end up with a comonotone rule $r'$ that is feasible under $\mu$ with the same total payoff as $r$ under $\mu$ and strictly fewer interior coordinates.

Otherwise, pick two interior coordinates, each with a positive mass of subjects. Strictly increase the value at one coordinate, while strictly decreasing the value at the other in such a way that the associated rule $r'$ treats the same mass of subjects as $r$ under $\mu$. At least one of the two ways to do this weakly increases total payoff under $\mu$.

Choose a way that weakly increases total payoff under $\mu$ and keep going. Again, we eventually end up with a comonotone rule $r'$ that is feasible under $\mu$ with weakly higher total payoff than $r$ under $\mu$ and strictly fewer interior coordinates. By repeating this process if necessary, we may conclude $p^{comonotone}(\mu)$ contains a rule whose payoff profile has at most one interior coordinate. Any payoff profile with at most one interior coordinate is the convex combination of at most two extreme points of $[y_0, y_1]$.
\end{proof}

For some targeted treatment problems, we can be more explicit about the structure of the rules specified by the comonotone policy.

\begin{definition}
Treatment effects are said to be single-peaked if there exists an $x^{peak}$ such that $\d$ is strictly increasing over $[1, x^{peak}]$ and strictly decreasing over $[x^{peak}, \vert X \vert]$.
\end{definition}

Special cases of single-peaked treatment effects include strictly decreasing treatment effects ($x^{peak} = 1$) and strictly increasing treatment effects ($x^{peak} = \vert X \vert$).

\begin{definition}
A comonotone rule $r$ is a margin rule if there exist an $\ul{x} \in \{0, 1, \ldots \vert X \vert - 1\}$ and a $\ol{y} \in (y_0(\ul{x} + 1), y_1(\vert X \vert)]$ satisfying $r(x) = 0$ for all $x < \ul{x}$, $y_r(\ul{x}) \in [y_0(\ul{x}), \min\{y_1(\ul{x}), \ol{y}\})$ if $\ul{x} > 0$, and $y_r(x) = \max\{y_0(x), \min\{y_1(x), \ol{y}\}\}$ for all $x > \ul{x}$.
\end{definition}

Let $r$ be a margin rule. Then the associated $\ul{x}$ is unique. The associated $\ol{y}$ is unique up to payoff gaps---that is, if $r$ has multiple intensive margins, then there exists an $x < \vert X \vert$ satisfying $y_1(x) < y_0(x+1)$ such that the set of intensive margins of $r$ is $[y_1(x), y_0(x+1)]$. One can think of $\ul{x}$ as an extensive margin and $\ol{y}$ as an intensive margin. Intuitively, subjects below the extensive margin are not treated, while every subject above it is treated in a way to get their payoff as close to the intensive margin as possible, which entails treatment with probability 1 if $y_1(x) \leq \ol{y}$ and treatment with probability 0 if $y_0(x) \geq \ol{y}$.

\begin{proposition}\label{single_peaked}
If treatment effects are single-peaked, then for every $\mu \in \D(X)$, $p^{comonotone}(\mu)$ contains a margin rule with extensive margin $\ul{x} < x^{peak}$.
\end{proposition}

In Figure \ref{fig: single_peaked}, treatment effects are single-peaked and a margin rule with extensive margin $\ul{x} < x^{peak}$ is depicted.

\begin{proof}
Fix $\mu$ and let $r$ be a comonotone rule that is feasible under $\mu$. Because $y_r$ is weakly increasing, there exists a $\ol{y} \geq y_r(x^{peak})$ such that, if type $x \geq x^{peak}$ is treated to get their payoff as close to $\ol{y}$ as possible, then the mass of subjects with type $x \geq x^{peak}$ who are treated is the same as under $r$. Define $r'$ to be the rule that does what is described above over $[x^{peak}, \vert X \vert]$ and equals $r$ over $[1, x^{peak})$. Then $r'$ is a comonotone rule that is feasible under $\mu$. Moreover, since treatment effects are strictly decreasing over $[x^{peak}, \vert X \vert]$, $r'$ achieves weakly higher total payoff under $\mu$ than $r$, since the change from $r$ to $r'$ weakly moves treatments from those who benefit less to those who benefit more.

Since $\ol{y} \geq y_r(x^{peak})$, $\ol{y} \geq y_{r'}(x)$ for all $x < x^{peak}$. Now, over $[1, x^{peak})$, move, as much as possible, treatment from lower types to higher types, while ensuring no type's payoff exceeds $\ol{y}$. This change weakly increases total payoff. The resulting feasible comonotone rule is a margin rule with intensive margin $\ol{y}$. Call it $r''$. Since, by construction, $y_{r''}(x^{peak}) = \max\{y_0(x^{peak}), \min\{y_1(x^{peak}), \ol{y}\}\}$, the extensive margin of $r''$ satisfies $\ul{x} < x^{peak}$.
\end{proof}

When treatment effects are strictly decreasing, the margin rule described in Proposition \ref{single_peaked} satisfies $\ul{x} = 0$. So, the comonotone policy tries to equalize payoffs across types as much as possible.

\begin{corollary}
Suppose treatment effects are strictly decreasing. Given a type distribution $\mu$, let $r_{\mu}$ be a supply-exhausting margin rule with extensive margin 0---all such rules coincide over $\Supp(\mu)$. Then $r \in p^{comonotone}(\mu)$ if and only if $r$ coincides with $r_{\mu}$ over $\Supp(\mu)$ and is comonotone. In particular, if $\mu$ has full support then $p^{comonotone}(\mu) = \{r_{\mu}\}$.
\end{corollary}

\begin{figure}[t]
  \centering
  \begin{subfigure}{.49\textwidth}
    \centering
    \scalebox{0.9}{%
 \executeiffilenewer{InkscapePics/decreasing.svg}{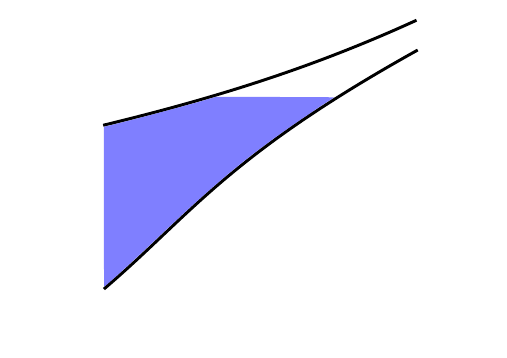}%
 {inkscape -z -D --file=InkscapePics/decreasing.svg %
 --export-pdf=InkscapePics/decreasing.pdf --export-latex}%
\begingroup%
  \makeatletter%
  \providecommand\color[2][]{%
    \errmessage{(Inkscape) Color is used for the text in Inkscape, but the package 'color.sty' is not loaded}%
    \renewcommand\color[2][]{}%
  }%
  \providecommand\transparent[1]{%
    \errmessage{(Inkscape) Transparency is used (non-zero) for the text in Inkscape, but the package 'transparent.sty' is not loaded}%
    \renewcommand\transparent[1]{}%
  }%
  \providecommand\rotatebox[2]{#2}%
  \newcommand*\fsize{\dimexpr\f@size pt\relax}%
  \newcommand*\lineheight[1]{\fontsize{\fsize}{#1\fsize}\selectfont}%
  \ifx\svgwidth\undefined%
    \setlength{\unitlength}{243.05388924bp}%
    \ifx\svgscale\undefined%
      \relax%
    \else%
      \setlength{\unitlength}{\unitlength * \real{\svgscale}}%
    \fi%
  \else%
    \setlength{\unitlength}{\svgwidth}%
  \fi%
  \global\let\svgwidth\undefined%
  \global\let\svgscale\undefined%
  \makeatother%
  \begin{picture}(1,0.70514548)%
    \lineheight{1}%
    \setlength\tabcolsep{0pt}%
    \put(0.06728913,0.32342945){\color[rgb]{0,0,0}\rotatebox{90}{\makebox(0,0)[lt]{\lineheight{1.25}\smash{\begin{tabular}[t]{l}Payoff\end{tabular}}}}}%
    \put(-0,0.04492341){\color[rgb]{0,0,0}\makebox(0,0)[lt]{\lineheight{1.25}\smash{\begin{tabular}[t]{l}Type:\end{tabular}}}}%
    \put(0.52701242,0.04562335){\color[rgb]{0,0,0}\makebox(0,0)[lt]{\lineheight{1.25}\smash{\begin{tabular}[t]{l}$X$\end{tabular}}}}%
    \put(0.84833387,0.66715236){\color[rgb]{0,0,0}\makebox(0,0)[lt]{\lineheight{1.25}\smash{\begin{tabular}[t]{l}$y_1$\end{tabular}}}}%
    \put(0.84865436,0.59443298){\color[rgb]{0,0,0}\makebox(0,0)[lt]{\lineheight{1.25}\smash{\begin{tabular}[t]{l}$y_0$\end{tabular}}}}%
    \put(0,0){\includegraphics[width=\unitlength,page=1]{decreasing.pdf}}%
  \end{picture}%
\endgroup%
}
    \caption{Strictly decreasing treatment effects.}
    \label{fig: decreasing}
  \end{subfigure}
  \begin{subfigure}{.49\textwidth}
    \centering
    \scalebox{0.9}{%
 \executeiffilenewer{InkscapePics/increasing.svg}{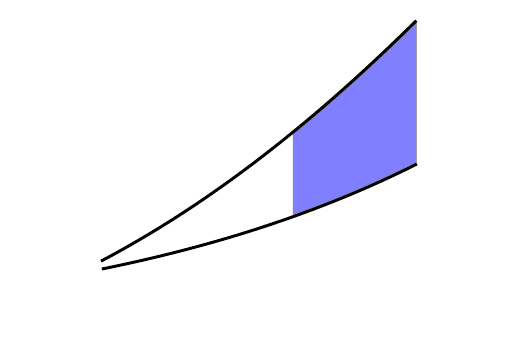}%
 {inkscape -z -D --file=InkscapePics/increasing.svg %
 --export-pdf=InkscapePics/increasing.pdf --export-latex}%
\begingroup%
  \makeatletter%
  \providecommand\color[2][]{%
    \errmessage{(Inkscape) Color is used for the text in Inkscape, but the package 'color.sty' is not loaded}%
    \renewcommand\color[2][]{}%
  }%
  \providecommand\transparent[1]{%
    \errmessage{(Inkscape) Transparency is used (non-zero) for the text in Inkscape, but the package 'transparent.sty' is not loaded}%
    \renewcommand\transparent[1]{}%
  }%
  \providecommand\rotatebox[2]{#2}%
  \newcommand*\fsize{\dimexpr\f@size pt\relax}%
  \newcommand*\lineheight[1]{\fontsize{\fsize}{#1\fsize}\selectfont}%
  \ifx\svgwidth\undefined%
    \setlength{\unitlength}{243.05388924bp}%
    \ifx\svgscale\undefined%
      \relax%
    \else%
      \setlength{\unitlength}{\unitlength * \real{\svgscale}}%
    \fi%
  \else%
    \setlength{\unitlength}{\svgwidth}%
  \fi%
  \global\let\svgwidth\undefined%
  \global\let\svgscale\undefined%
  \makeatother%
  \begin{picture}(1,0.70514548)%
    \lineheight{1}%
    \setlength\tabcolsep{0pt}%
    \put(0.06728913,0.32342945){\color[rgb]{0,0,0}\rotatebox{90}{\makebox(0,0)[lt]{\lineheight{1.25}\smash{\begin{tabular}[t]{l}Payoff\end{tabular}}}}}%
    \put(-0,0.04492341){\color[rgb]{0,0,0}\makebox(0,0)[lt]{\lineheight{1.25}\smash{\begin{tabular}[t]{l}Type:\end{tabular}}}}%
    \put(0.52701242,0.04562335){\color[rgb]{0,0,0}\makebox(0,0)[lt]{\lineheight{1.25}\smash{\begin{tabular}[t]{l}$X$\end{tabular}}}}%
    \put(0.84833387,0.66715236){\color[rgb]{0,0,0}\makebox(0,0)[lt]{\lineheight{1.25}\smash{\begin{tabular}[t]{l}$y_1$\end{tabular}}}}%
    \put(0.84865436,0.37225989){\color[rgb]{0,0,0}\makebox(0,0)[lt]{\lineheight{1.25}\smash{\begin{tabular}[t]{l}$y_0$\end{tabular}}}}%
    \put(0,0){\includegraphics[width=\unitlength,page=1]{increasing.pdf}}%
  \end{picture}%
\endgroup%
}
    \caption{Strictly increasing treatment effects.}
    \label{fig: increasing}
  \end{subfigure}
  \caption{} 
\end{figure}

Figure \ref{fig: decreasing} depicts a margin rule with extensive margin 0 when treatment effects are strictly decreasing.

\begin{proof}
Fix $\mu$. Let $r_{\mu}$ and $r_{\mu}'$ be supply-exhausting margin rules with extensive margin 0. Let $\ol{y}_{\mu}$ and $\ol{y}_{\mu}'$ denote their smallest intensive margins. Suppose there is an $x' \in \Supp(\mu)$ such that $r_{\mu}(x') \neq r_{\mu}'(x')$. Then $\ol{y}_{\mu} \neq \ol{y}_{\mu}'$ and $\int r_{\mu} d\mu \neq \int r_{\mu}' d\mu$. Contradiction.

Now let $r \in p^{comonotone}(\mu)$. Then $r$ is obviously comonotone. Also, $y_r$ is weakly increasing whereas $\ol{y}_{\mu}$ is as flat as possible. Suppose $r$ does not coincide with $r_{\mu}$ over $\Supp(\mu)$. Then since both $r$ and $r_{\mu}$ are supply-exhausting, there exists an $x'$ such that for all $x < x'$, $r(x) \leq r_{\mu}(x)$ with at least one strict inequality at a type $x \in \Supp(\mu)$, and for all $x \geq x'$, $r(x) \geq r_{\mu}(x)$ with at least one strictly inequality at a type $x \in \Supp(\mu)$. Thus, relative to $r_{\mu}$, $r$ treats the same mass of subjects but strictly favors treating subjects with types $x \geq x'$. Since treatment effects are strictly decreasing, the total payoff of $r$ is strictly lower than that of $r_{\mu}$ under $\mu$. Since $r_{\mu}$ is comonotone and feasible under $\mu$, we have a contradiction.

We have now proved that if $r \in p^{comonotone}(\mu)$, then $r$ coincides with $r_{\mu}$ over $\Supp(\mu)$ and is comonotone. The converse direction follows from the fact that all rules that coincide with $r_{\mu}$ over $\Supp(\mu)$ generate the same total payoff under $\mu$.
\end{proof}

A similar argument yields

\begin{corollary}
Suppose treatment effects are strictly increasing. Given a type distribution $\mu$, let $r_{\mu}$ be a supply-exhausting margin rule with intensive margin $y_1(\vert X \vert)$ or with extensive margin $\vert X \vert - 1$ satisfying $r_{\mu}(\vert X \vert - 1) = 0$---all such rules coincide over $\Supp(\mu)$. Then $r \in p^{comonotone}(\mu)$ if and only if $r$ coincides with $r_{\mu}$ over $\Supp(\mu)$ and is comonotone. In particular, if $\mu$ has full support then $p^{comonotone}(\mu) = \{r_{\mu}\}$.
\end{corollary}

Figure \ref{fig: increasing} depicts a margin rule with intensive margin $y_1(\vert X \vert)$ when treatment effects are strictly increasing.

\begin{lemma}\label{selection}
Let $p$ be worst-case optimal. If $p^*$ is an admissible policy that is a set-valued selection of $p$, then $p^*$ is also worst-case optimal.
\end{lemma}

\begin{proof}
Since $p^*$ is a set-valued selection of $p$, $\E(p^*, \pi) \subset \E(p, \pi)$ for all $\pi$. Since $p^*$ is admissible, $V(p^*)$ is defined and $V(p^*) \geq V(p)$. Since $p$ is worst-case optimal, $V(p^*) \leq V(p)$. 
\end{proof}

\begin{corollary}
The greedy policy is worst-case optimal when treatment effects are strictly increasing.
\end{corollary}

\begin{proof}
The greedy policy is admissible. Suppose treatment effects are strictly increasing. Then every greedy rule $r$ other than the trivial no treatment rule is a margin rule with intensive margin $y_1(\vert X \vert)$ or with extensive margin $\vert X \vert - 1$ satisfying $r(\vert X \vert - 1) = 0$. So by the previous corollary, the greedy policy is a set-valued selection of the comonotone policy. The result now follows from Lemma \ref{selection}.
\end{proof}

\subsection{Proof of Theorem \ref{greedy_worst_case}}

Fix $q < 1$. Choose the remaining parameters of the model as follows: There are two types. As in the introductory example, let us denote the types by $i$ and $a$; normalize the payoffs of inactives under no treatment and treatment to $y_0(i) = 0$ and $y_1(i) = 1$, respectively; set $y_0(a) = q$ and $y_1(a) \in [1, 1+q)$, so that $\d(i) > \d(a)$; and let $\mu_0 = (0, 1)$.

For each positive integer $k$, fix a cost function $c_k$ satisfying $c_k(a, i) = 1/k$ and $c_k(i, a)$ is prohibitive (e.g., $c_k(i, a) > y_1(a) - y_0(i)$). Define the population $\pi_k$ satisfying $\pi_k(a, c_k) = 1$.

Let $k$ be sufficiently large so that $q + \frac{1}{k} \leq 1$. Given population $\pi_k$, let $\s_k$ be a strategy profile satisfying
\begin{align*}
\s_k(\{(a, c_k, i)\}) = \frac{q}{q + \frac{1}{k}} \mbox{\ \ and\ \ } \s_k(\{(a, c_k, a)\}) = 1 - \frac{q}{q + \frac{1}{k}}.
\end{align*}
Let $\mu_k$ be the ex post type distribution under $\s_k$. Let $r_k$ satisfy $r_k(i) = q + \frac{1}{k}$ and $r_k(a) = 0$. Since $\d(i) > \d(a)$, $r_k \in p^{greedy}(\mu_k)$. Since $y_{r_k}(i) - c_k(a, i) = q + \frac{1}{k} - \frac{1}{k} = q - 0 = y_{r_k}(a)$, $(r_k, \s_k) \in \E(p^{greedy}, \pi_k)$. Thus, the worst-case surplus of $p^{greedy}$ is at most
\begin{align*}
\int y_{r_k} d \mu_k - \int y_0 d\mu_0 = \left(q + \frac{1}{k}\right) \frac{q}{q + \frac{1}{k}} + q \left(1 - \frac{q}{q + \frac{1}{k}}\right) - q = \frac{q \cdot \frac{1}{k}}{q + \frac{1}{k}}.
\end{align*}
Letting $k \rightarrow \infty$ implies the worst-case surplus of the greedy policy is 0.

Since $q > 0$ and treatment effects are positive, $S^{comonotone} > 0$. 

\subsection{Proof of Theorem \ref{prohibitive}}\label{prohibitive_proof}

The theorem is obviously true when $q = 1$. So assume $q < 1$.

Recall, when types are fixed, the surplus of the comonotone policy is $S^{comonotone} = \max_{\mbox{\scriptsize comonotone rule } r, \int r d\mu_0 \leq q} \int r \d d\mu_0$. Our proof strategy is to find a tractable comonotone rule $r^*$ that is feasible under $\mu_0$ and prove $\frac{\int r^* \d d\mu_0}{S^{greedy}} \geq \p(q)$. This will then imply $\frac{S^{comonotone}}{S^{greedy}} \geq \p(q)$, since $S^{comonotone}$ must be weakly larger than $\int r^* \d d\mu_0$.

A natural candidate $r^*$ is any element of $p^{comonotone}(\mu_0)$. As we saw in Section \ref{structure}, such an $r^*$ can be quite tractable, such as when treatment effects are single-peaked. However, in general, the most we can say is Proposition \ref{singleton}, which characterizes the payoff profile of $r^*$ as the convex combination of two extreme points of $[y_0, y_1]$. This extreme-point characterization is not sufficiently tractable.

Another candidate $r^*$ is the \emph{uniform rule} that treats every type with probability $q$. Obviously, the uniform rule is comonotone and is feasible under any type distribution. Additionally, the uniform rule is very tractable. Nevertheless, it is a poor choice since treatment probability under the uniform rule is uncorrelated with treatment effect. 

Perhaps the simplest rule under which treatment probability is positively correlated with treatment effect is a ``uniform shortfall" rule. Given $\g > 0$, the uniform shortfall rule $r^{\g}$ has a payoff profile that is $\g$ less than the payoff profile under treatment---that is, $y_{r^{\g}}(x) = y_1(x) - \g$ for all $x \in X$, or, equivalently,
\begin{align}\label{benefit_to_prob}
\d(x) (1 - r^{\g}(x)) = \g \ \ \ \ \mbox{for all $x \in X$.}
\end{align}
Notice that the larger is $\d(x)$, the larger is $r^{\g}(x)$. Thus, $r^{\g}$ is positively correlated with $\d$. Moreover, the payoff profile of $r^{\g}$ is $y_1 - \g$, which is obviously comonotonic with $y_0, y_1$. So, $r^{\g}$ is a comonotone rule. Naturally, we want the shortfall to be as small as possible. Let $\g^*$ be the shortfall quantity such that $\int r^{\g^*} d \mu_0 = q$. Our goal is to prove
\begin{align*}
\frac{\int r^{\g^*} \d d\mu_0}{S^{greedy}} \geq \p(q).
\end{align*}

One potential complication is that the shortfall quantity $\g^*$ may exceed $\d(x)$ for some $x$, which would then imply negative treatment probabilities for those types. Since this is only an informal argument (the formal proof is in the appendix), let us not worry about it. Assume the parameters of the model are such that $\g^* \leq \d(x)$ for all $x \in X$.

Let $r^{greedy} \in p^{greedy}(\mu_0)$. Intuitively, $r^{greedy}$ targets the types with the largest treatment effects, treating them with probability 1 and all others with probability 0. Again, there is a potential complication, as there may be a marginal type that $r^{greedy}$ must treat with probability strictly between 0 and 1. Let us not worry about it. Assume $X$ can be partitioned into $H \sqcup L$ such that
\begin{align*}
r^{greedy}(x) =
\begin{cases}
1	& \mbox{ if $x \in H$}\\
0	& \mbox{ if $x \in L$}
\end{cases}.
\end{align*}
This assumption implies $\mu_0(H) = q$ and $\mu_0(L) = 1-q$. Let us now examine the performance of $r^{\g^*}$ over $H$ and $L$ separately.

By definition of uniform shortfall, the surplus generated by $r^{\g^*}$ over $H$ satisfies
\begin{align}\label{H_bound}
\int_H r^{\g^*} \d d\mu_0 	& = \int_H (\d - \g^*) d\mu_0 = \int r^{greedy} \d d\mu_0 - \g^* \int_H d\mu_0
					= S^{greedy} - \g^* q.
\end{align}

Next, consider the surplus generated by $r^{\g^*}$ over $L$. Using \eqref{benefit_to_prob}, we can show
\begin{align*}
\int_L r^{\g^*} \d d\mu_0 = \int_L \frac{r^{\g^*} \g^*}{1-r^{\g^*}} d\mu_0 = (1-q) \Ex_{\frac{\mu_0}{1-q}1_L} \left[ \frac{r^{\g^*} \g^*}{1-r^{\g^*}} \right],
\end{align*}
where $\frac{\mu_0}{1-q}1_L$ is the probability measure defined to be $\frac{\mu_0}{1-q}$ over $L$ and 0 over $H$. Since $\frac{r^{\g^*} \g^*}{1-r^{\g^*}}$ is a convex function of $r^{\g^*}$, Jensen's inequality implies 
\begin{align*}
\Ex_{\frac{\mu_0}{1-q}1_L} \left[ \frac{r^{\g^*} \g^*}{1-r^{\g^*}} \right] \geq \frac{\Ex_{\frac{\mu_0}{1-q}1_L}[r^{\g^*}] \g^*}{1-\Ex_{\frac{\mu_0}{1-q}1_L}[r^{\g^*}]}.
\end{align*}
Let $\ell = \int_L r^{\g^*} d\mu_0$, the mass of subjects treated by $r^{\g^*}$ but not by $r^{greedy}$. Then $\Ex_{\frac{\mu_0}{1-q}1_L}[r^{\g^*}] = \frac{\ell}{1-q}$. Plugging this into the inequality above yields
\begin{align}\label{L_bound}
\int_L r^{\g^*} \d d\mu_0 \geq  (1-q) \frac{\frac{\ell}{1-q} \g^*}{1 - \frac{\ell}{1-q}} = \frac{\ell \g^*}{1 - \frac{\ell}{1-q}}.
\end{align}

Combining \eqref{H_bound} and \eqref{L_bound},
\begin{align}\label{HL_bound}
\frac{\int r^{\g^*} \d d\mu_0}{S^{greedy}} = \frac{\int_H r^{\g^*} \d d\mu_0 + \int_L r^{\g^*} \d d\mu_0}{S^{greedy}} \geq \frac{S^{greedy} - \g^* q + \frac{\ell \g^*}{1 - \frac{\ell}{1-q}}}{S^{greedy}} = 1 - \frac{\g^* q - \frac{\ell \g^*}{1 - \frac{\ell}{1-q}}}{S^{greedy}}.
\end{align}
The last step is to replace the $S^{greedy}$ in the expression on the right with a lower bound in terms of $\g^*$, $q$, and $\ell$.

Using \eqref{benefit_to_prob} again, we have
\begin{align*}
S^{greedy} = \int_H \d d\mu_0 = \int_H \frac{\g^*}{1-r^{\g^*}} d\mu_0 = q \Ex_{\frac{\mu_0}{q} 1_H} \left[\frac{\g^*}{1-r^{\g^*}}\right].
\end{align*}
Like $\frac{r^{\g^*} \g^*}{1-r^{\g^*}}$ from before, $\frac{\g^*}{1-r^{\g^*}}$ is a convex function of $r^{\g^*}$. Jensen's inequality implies
\begin{align*}
\Ex_{\frac{\mu_0}{q} 1_H} \left[\frac{\g^*}{1-r^{\g^*}}\right] \geq \frac{\g^*}{1-\Ex_{\frac{\mu_0}{q} 1_H}[r^{\g^*}]}.
\end{align*}
Since $\int r^{\g^*} d\mu_0 = q$, $\int_H r^{\g^*} d\mu_0 = q - \ell$. So $\Ex_{\frac{\mu_0}{q} 1_H}[r^{\g^*}] = \frac{q - \ell}{q}$ and
\begin{align}\label{greedy_bound}
S^{greedy} \geq  q \frac{\g^*}{1 - \frac{q-\ell}{q}} = \frac{q^2 \g^*}{\ell}.
\end{align}
Substituting this lower bound into \eqref{HL_bound} yields
\begin{align*}
\frac{\int r^{\g^*} \d d\mu_0}{S^{greedy}} \geq 1 - \frac{\g^* q - \frac{\ell \g^*}{1 - \frac{\ell}{1-q}}}{\frac{q^2 \g^*}{\ell}} = 1 - \frac{\ell}{q} \cdot \frac{1-q-\frac{\ell}{q}}{1-q-\ell}.
\end{align*}
By letting $\ell$ vary within the interval $[0, 1-q]$, the expression on the right achieves its minimum value, $\p(q)$, at $\ell = (1-q) - \sqrt{(1-q)^3}$.

See the appendix for a formal proof of $\frac{S^{comonotone}}{S^{greedy}} \geq \p(q)$ based on this argument.
\\
\\
\textit{Tightness of the lower bound $\p(q)$}.

The bound is clearly tight when treatment supply $q = 1$. Let us explicitly construct a model with treatment supply $q \in (0, 1)$ in which $\frac{S^{comonotone}}{S^{greedy}} = \p(q)$.

There are two types. As in the introductory example, let us denote the types by $i$ and $a$; normalize the payoffs of inactives under no treatment and treatment to $y_0(i) = 0$ and $y_1(i) = 1$, respectively; set $y_0(a) = \frac{1}{1 + \sqrt{1-q}}$ and $y_1(a) = 1$; and let $\mu_0 = (q, 1-q)$.

We now walk through the earlier argument for why $\frac{S^{comonotone}}{S^{greedy}} \geq \p(q)$ and show that, in our example, it reduces to a formal proof that $\frac{S^{comonotone}}{S^{greedy}} = \p(q)$. Indeed, it was playing around with the binary-type case that first led to the conjecture that $\p(q)$ is a tight lower bound on $\frac{S^{comonotone}}{S^{greedy}}$.

It is straightforward to check that $\g^* = \frac{1-q}{1+\sqrt{1-q}} < \frac{\sqrt{1-q}}{1+\sqrt{1-q}} = \d(a) < \d(i)$. Thus, the first potential complication of the earlier argument is not relevant in this example---the uniform shortfall $\g^*$ does not exceed any treatment effect and $r^{\g^*}$ is a well-defined rule.

Since this example involves strictly decreasing treatment effects and $y_1$ is constant, the first corollary to Proposition \ref{single_peaked} implies $r^{\g^*} \in p^{comonotone}(\mu_0)$ and $S^{comonotone} = \int r^{\g^*} \d d\mu_0$. Thus, it suffices to prove $\frac{\int r^{\g^*} \d d\mu_0}{S^{greedy}} = \p(q)$.

In addition, since $\mu_0(i) = q$, the rule specified by the greedy policy under $\mu_0$ is to treat inactives with probability 1 and actives with probability 0. So, the second potential complication of the earlier argument is also not relevant in this example: The greedy rule does not treat any type with probability strictly between 0 and 1. These two potential complications were the only things preventing the earlier argument from being a formal proof of $\frac{\int r^{\g^*} \d d\mu_0}{S^{greedy}} \geq \p(q)$.

In this example, $H$ and $L$ are singleton sets: $H = \{i\}$ and $L = \{a\}$. So the two applications of Jensen's inequality in the earlier argument are both trivial. Inequalities \eqref{L_bound} and \eqref{greedy_bound} become equalities, and we have 
\begin{align*}
\frac{\int r^{\g^*} \d d\mu_0}{S^{greedy}} = 1 - \frac{\ell}{q} \cdot \frac{1-q-\frac{\ell}{q}}{1-q-\ell}.
\end{align*}

Recall that $\ell$ is the mass of actives treated by $r^{\g^*}$. By definition of $r^{\g^*}$, $\ell$ satisfies
\begin{align*}
\frac{1-q - \ell}{1-q} \d(a) = \frac{1-q - \ell}{1-q} \frac{\sqrt{1-q}}{1+\sqrt{1-q}} = \g^* = \frac{1-q}{1+\sqrt{1-q}}.
\end{align*}
Solving for $\ell$ yields $\ell = (1-q) - \sqrt{(1-q)^3}$, in which case
\begin{align*}
1 - \frac{\ell}{q} \cdot \frac{1-q-\frac{\ell}{q}}{1-q-\ell}	& = 1 - \frac{(1-q) - \sqrt{(1-q)^3}}{q} \cdot \frac{1-q-\frac{(1-q) - \sqrt{(1-q)^3}}{q}}{\sqrt{(1-q)^3}}\\
										& = 1 - (1-q) \frac{1 - \sqrt{1-q}}{q} \cdot \frac{1-q-(1-q)\frac{1 - \sqrt{1-q}}{q}}{\sqrt{(1-q)^3}}\\
										& = 1 - (1-q) \frac{1}{1 + \sqrt{1-q}} \cdot \frac{1-\frac{1}{1 + \sqrt{1-q}}}{\sqrt{1-q}}\\
										& = 1 - \left( \frac{\sqrt{1-q}}{1+\sqrt{1-q}} \right)^2 = \p(q).
\end{align*}

\section{Limits of the Comonotone Policy}\label{limits}

\subsection{Cost-Adjusted Total Payoffs}\label{limits_cost}

Recall that the total payoff of a rule $r$ under a strategy profile $\s$ is
\begin{align*}
\int_{X \times C \times X} y_r(x') d \s(x, c, x'),
\end{align*}
which does not factor in the costs associated with changing types. While we have argued that it can be quite natural to not factor in type-changing costs, sometimes it may make sense to include such costs when evaluating policies. 

Define the cost-adjusted total payoff of a rule $r$ under a strategy profile $\s$ to be
\begin{align*}
\int_{X \times C \times X} (y_r(x') - c(x, x')) d \s(x, c, x').
\end{align*}
The cost-adjusted value of a policy $p$ given a population $\pi$, when $\E(p, \pi) \neq \emptyset$, and the cost-adjusted worst-case value of an admissible $p$ are then, respectively,
\begin{align*}
V^{cost}(p, \pi)	& =  \inf_{(r^*, \s^*) \in \E(p, \pi)} \int_{X \times C \times X} (y_{r^*}(x') - c(x, x')) d \s^*(x, c, x'),\\
V^{cost}(p) 	& = \inf_{\mbox{\scriptsize population } \pi} V^{cost}(p, \pi).
\end{align*}
A policy $p^*$ is cost-adjusted worst-case optimal if it is admissible and $V^{cost}(p^*) \geq V^{cost}(p)$ for all admissible $p$.

In this section, we characterize cost-adjusted worst-case optimal policies when treatment effects are strictly decreasing and strictly increasing. We then extend these results to derive a general lower bound on the maximum cost-adjusted worst-case value.

\begin{lemma}\label{property_A}
Suppose an admissible policy $p$ satisfies
\begin{itemize}
  \item[\textbf{(A)}] Given any population $\pi$ and $(r^*, \s^*) \in \E(p, \pi)$, there is an $r_0 \in p(\mu_0)$ such that $\s^*(\{(x, c, x')\ \vert\ y_{r^*}(x') - c(x, x') \geq y_{r_0}(x)\}) = 1$.
\end{itemize}
Then $p$'s worst-case and cost-adjusted worst-case values both equal $\inf_{r \in p(\mu_0)} \int y_r d\mu_0$, which is $p$'s value when types are fixed.
\end{lemma}

\begin{proof}
If $p$ is admissible then $V^{cost}(p) \leq V(p) \leq V^{fixed}(p) = \inf_{r \in p(\mu_0)} \int y_r d\mu_0$.

Suppose $p$ satisfies (A). Given $\pi$ and $(r^*, \s^*) \in \E(p, \pi)$, let $r_0$ be as in (A). Then the cost-adjusted total payoff of $r^*$ under $\s^*$ is
\begin{align*}
	& \int_{X \times C \times X} (y_{r^*}(x') - c(x, x')) d\s^*(x, c, x')\\
\geq 	& \int_{X \times C \times X} y_{r_0}(x) d\s^*(x, c, x')\\
= 	& \int y_{r_0} d\mu_0\\
\geq 	& \inf_{r \in p(\mu_0)} \int y_r d\mu_0.
\end{align*}
The inequality implies $V^{cost}(p) \geq \inf_{r \in p(\mu_0)} \int y_r d\mu_0$. Since $V^{cost}(p) \leq V(p) \leq V^{fixed}(p) = \inf_{r \in p(\mu_0)} \int y_r d\mu_0$, we have $V^{cost}(p) = V(p) = V^{fixed}(p) = \inf_{r \in p(\mu_0)} \int y_r d\mu_0$.
\end{proof}

\begin{corollary}
If treatment effects are strictly decreasing, then there exists a set-valued selection of the comonotone policy that is cost-adjusted worst-case optimal.
\end{corollary}

\begin{proof}
It suffices to show that when treatment effects are strictly decreasing, there is an admissible policy $p^*$ that is a set-valued selection of the comonotone policy and satisfies (A). Then by Theorem \ref{optimal}, Lemma \ref{selection}, and Lemma \ref{property_A}, we have $V^{cost}(p) \leq V(p) \leq V(p^{comonotone}) = V(p^*) = V^{cost}(p^*)$ for all admissible $p$.

Suppose treatment effects are strictly decreasing. Given any $\mu$, let $p^*(\mu)$ be the set of all supply-exhausting margin rules with extensive margin 0. The first corollary to Proposition \ref{single_peaked} implies $p^*$ is a set-valued selection of the comonotone policy. Since $p^*$ is upper hemi-continuous and its set values are all non-empty, contractible, and compact, $p^*$ is admissible by Lemma \ref{eq_existence}.

Given a population $\pi$, let $(r^*, \s^*) \in \E(p^*, \pi)$ and $\mu^*$ be the corresponding equilibrium type distribution. Let $\ol{y}^*$ be an intensive margin of $r^*$. Similarly, let $r_0 \in p^*(\mu_0)$ and let $\ol{y}_0$ be its smallest intensive margin. Since $\mu^*$ first-order stochastic dominates $\mu_0$, $\ol{y}^* \geq \ol{y}_0$, which then implies $y_{r^*} \geq y_{r_0}$.

By the definition of equilibrium, we have $\s^*(\{(x, c, x')\ \vert\ y_{r^*}(x') - c(x, x') \geq y_{r^*}(x)\}) = 1$. Since $y_{r^*} \geq y_{r_0}$, we have $\s^*(\{(x, c, x')\ \vert\ y_{r^*}(x') - c(x, x') \geq y_{r_0}(x)\}) = 1$. Therefore, $p^*$ satisfies (A).
\end{proof}

\begin{corollary}
If treatment effects are strictly increasing, then the uniform policy, which specifies the uniform rule at all type distributions, is cost-adjusted worst-case optimal.
\end{corollary}

As an abuse of notation, let $q$ denote the uniform rule which, recall, treats all types with probability $q$. Let $p_q$ denote the uniform policy.

\begin{proof}
Since $p_q$ is constant and $p_q(\mu)$ is a singleton for all $\mu$, $p_q$ is admissible by Lemma \ref{eq_existence}. Looking at the definition of (A), if $p = p_q$, then $r_0 = r^* = q$. The condition on $\s^*$ then reduces to requiring that all subjects best-respond to $q$, which $\s^*$ satisfies as an equilibrium strategy profile. So $p_q$ satisfies (A).

By Lemma \ref{property_A}, $V^{cost}(p_q) = \int y_q d\mu_0$. Thus, it suffices to show $V^{cost}(p) \leq \int y_q d\mu_0$ for all admissible $p$.

Fix an admissible policy $p$ and let $\pi$ be a population in which everyone has a cost function $c$ satisfying
\begin{itemize}
  \item $c(x, x')$ is prohibitive for all $x > x'$, and
  \item $c(x, x') = y_q(x') - y_q(x)$ for all $x < x'$.
\end{itemize}
Let $(r^*, \s^*) \in \E(p, \pi)$ with equilibrium type distribution $\mu^*$. Since $c(x, x') = y_q(x') - y_q(x)$ for all $x < x'$, no subject will change to a type $x$ satisfying $r^*(x) \leq q$ if there is a higher type $x'$ satisfying $r^*(x') > q$. This means there exists an $x^*$ such that for any $x \in \Supp(\mu^*)$, $r^*(x) > q$ if $x < x^*$ and $r^*(x) \leq q$ if $x \geq x^*$.

So, relative to $q$, $r^*$ treats weakly fewer subjects and weakly favors treating subjects with types $x < x^*$. Since treatment effects are strictly increasing, $\int y_{r^*} d\mu^* \leq \int y_q d\mu^*$. Also, since it is too costly for anyone to lower their type, $\s^*(\{(x, c, x')\ \vert\ x \leq x'\}) = 1$. Together, these two facts imply that the cost-adjusted total payoff of $r^*$ under $\s^*$ is at most $\int y_q d\mu_0$:
\begin{align*}
	& \int_{X \times C \times X} (y_{r^*}(x') - c(x, x')) d\s^*(x, c, x')\\
\leq	& \int_{X \times C \times X} (y_q(x') - c(x, x')) d\s^*(x, c, x')\\
=	& \int_{X \times C \times X} y_q(x) d\s^*(x, c, x')\\
=	& \int y_q d\mu_0.
\end{align*}
Consequently, $V^{cost}(p) \leq V^{cost}(p, \pi) \leq \int y_q d\mu_0$.
\end{proof}

We now generalize the previous two corollaries by deriving a lower bound on the maximum cost-adjusted worst-case value that is tight when treatment effects are strictly decreasing or strictly increasing.

\begin{definition}
A rule is bimonotone if its payoff profile is weakly increasing but its profile of treatment probabilities is weakly decreasing.
\end{definition}

\begin{corollary}
The maximum cost-adjusted worst-case value is at least
\begin{align}\label{bimon_bound}
\max_{\mbox{\scriptsize bimonotone rule } r, \int r d\mu_0 \leq q} \int y_r d\mu_0.
\end{align}
The lower bound is tight when treatment effects are strictly decreasing or strictly increasing.
\end{corollary}

\begin{proof}
The $r_{\mu}$ in the first corollary to Proposition \ref{single_peaked} is bimonotone. Since any bimonotone rule is comonotone, we have that when treatment effects are strictly decreasing,
\begin{align*}
\max_{\mbox{\scriptsize bimonotone rule } r, \int r d\mu_0 \leq q} \int y_r d\mu_0 = \max_{\mbox{\scriptsize comonotone rule } r, \int r d\mu_0 \leq q} \int y_r d\mu_0.
\end{align*}

By definition of bimonotonicity, any feasible bimonotone rule treats weakly fewer subjects and weakly favors treating lower types, relative to the uniform rule. Since the uniform rule is bimonotone, we have that when treatment effects are strictly increasing, 
\begin{align*}
\max_{\mbox{\scriptsize bimonotone rule } r, \int r d\mu_0 \leq q} \int y_r d\mu_0 = \int y_q d\mu_0.
\end{align*}

The first two corollaries to Lemma \ref{property_A} then imply that the lower bound is tight when treatment effects are strictly decreasing or strictly increasing.

To prove the first part of this corollary, it suffices to construct an admissible policy $p$ satisfying (A) with the property that $p(\mu_0) \subset \argmax_{\mbox{\scriptsize bimonotone rule } r, \int r d\mu_0 \leq q} \int y_r d\mu_0$.

Pick an $r_{\mu_0} \in \argmax_{\mbox{\scriptsize bimonotone rule } r, \int r d\mu_0 \leq q} \int y_r d\mu_0$. Then $r_{\mu_0}$ is feasible under any $\mu$ that first-order stochastic dominates $\mu_0$. Let $p(\mu) = \{r_{\mu_0}\}$ for all $\mu$ that first-order stochastic dominates $\mu_0$. For all other $\mu$, let $p(\mu)$ specify a comonotone rule that is feasible under $\mu$. Then $p$ is admissible.

To see why, consider the constant ``policy" $\td{p}$ satisfying $\td{p}(\mu) = \{r_{\mu_0}\}$ for all $\mu$. Technically speaking, $\td{p}$ is not a policy since $r_{\mu_0}$ is not feasible under some $\mu$. However, the definition of equilibrium still makes sense applied to $\td{p}$. Since $\td{p}$ is constant and each $\td{p}(\mu)$ is a singleton for all $\mu$, $\td{p}$ is admissible by Lemma \ref{eq_existence}. Fix a population $\pi$ and let $(r^*, \s^*) \in \E(\td{p}, \pi)$ with corresponding equilibrium type distribution $\mu^*$. Since $r_{\mu_0}$ is comonotone, $\mu^*$ first-order stochastic dominates $\mu_0$, in which case $\td{p}(\mu^*) = p(\mu^*)$. This means $(r^*, \s^*)$ is also an equilibrium of $p$ given $\pi$. So $\E(p, \pi) \neq \emptyset$.

Given a population $\pi$, let $(r^*, \s^*) \in \E(p, \pi)$ with equilibrium type distribution $\mu^*$. Since $r^*$ is comonotone, $\mu^*$ first-order stochastic dominates $\mu_0$ and $r^* = r_{\mu_0}$. By definition of equilibrium, $\s^*(\{(x, c, x')\ \vert\ y_{r^*}(x') - c(x, x') \geq y_{r^*}(x)\}) = 1$ which is the same as $\s^*(\{(x, c, x')\ \vert\ y_{r^*}(x') - c(x, x') \geq y_{r_{\mu_0}}(x)\}) = 1$. Thus, $p$ satisfies (A).
\end{proof}

The first corollary to Lemma \ref{property_A} shows that, if treatment effects are strictly decreasing, then there is a set-valued selection of the comonotone policy that remains optimal when the rubric changes from worst-case value to cost-adjusted worst-case value. By contrast, if treatment effects are strictly increasing, any set-valued selection of the comonotone policy that contains the greedy policy is not cost-adjusted worst-case optimal except in some trivial targeted treatment problems.

\begin{proposition}
Suppose treatment effects are strictly increasing and let $p$ be a set-valued selection of the comonotone policy containing the greedy policy. Then $p$ is admissible, and $p$ is cost-adjusted worst-case optimal if and only if everyone has the highest type ex ante. If no one has the highest type ex ante, then the cost-adjusted worst-case surplus of $p$ is 0.
\end{proposition}

\begin{proof}
Let $p$ be a set-valued selection of the comonotone policy that contains the greedy policy. Since the greedy policy is admissible, so is $p$. 

Consider a population in which everyone has a cost function $c$ satisfying
\begin{itemize}
  \item $c(x, x')$ is prohibitive unless $x' = x$ or $x' = \vert X \vert$, and
  \item $c(x, \vert X \vert) = y_q(\vert X \vert) - y_0(x)$ for all $x < \vert X \vert$.
\end{itemize}
An equilibrium of $p$ given this population is where all subjects change to type $\vert X \vert$ and type $\vert X \vert$ subjects are treated with probability $q$ while all other types are treated with probability 0. The cost-adjusted total payoff of this equilibrium is
\begin{align*}
y_q(\vert X \vert) - \int_{x \leq \vert X \vert} c(x, \vert X \vert) d\mu_0 = \int_{x < \vert X \vert} y_0 d\mu_0 + \mu_0(\vert X \vert) y_q(\vert X \vert).
\end{align*}

Now let $\pi$ be an arbitrary population and let $(r^*, \s^*) \in \E(p, \pi)$ with corresponding equilibrium type distribution $\mu^*$. Every subject with ex ante type $x$ is obviously weakly better off under the equilibrium than not changing their type and receiving no treatment. If $\mu_0(\vert X \vert) > 0$, then since $\mu^*$ first-order stochastic dominates $\mu_0$, $\mu^*(\vert X \vert) > 0$. In this case, since treatment effects are strictly increasing, $r^*(\vert X \vert) \geq q$. So every ex ante type $\vert X \vert$ subject is weakly better off under the equilibrium than receiving treatment with probability $q$. This proves that the cost-adjusted total payoff of $(r^*, \s^*)$ is at least the cost-adjusted total payoff of the equilibrium described earlier. Thus,
\begin{align*}
V^{cost}(p) = \int_{x < \vert X \vert} y_0 d\mu_0 + \mu_0(\vert X \vert) y_q(\vert X \vert).
\end{align*}
The result now follows.
\end{proof}

\subsection{Beyond Comonotonicity}\label{limits_payoff}

We now drop the assumption that the payoff profiles under no treatment and treatment are comonotonic. Without the assumption, there need not be an order $\geq$ over the type space $X$ with respect to which both $y_0$ and $y_1$ are weakly increasing.

In this section, we derive a general lower bound on the maximum worst-case value when $y_0$ and $y_1$ are not comonotonic. We then use it to characterize worst-case optimal policies when $y_0$ and $y_1$ are collinear but not comonotonic.

 Let $\a_0 \in [0, 1]$ be the largest weighting such that $\a_0 y_1 + (1-\a_0)y_0$ is comonotonic with $y_0$. Fix an order $\geq_0$ over $X$ such that $y_0$ and $\a_0 y_1 + (1-\a_0)y_0$ are weakly increasing. Call a rule $0$-monotone if its payoff profile is weakly increasing with respect to $\geq_0$.

\begin{definition}
The 0-monotone policy $p^{0-monotone}$ satisfies
\begin{align*}
p^{0-monotone}(\mu) = \argmax_{\mbox{\scriptsize 0-monotone rule } r,\ r \leq \a_0,\ \int r d\mu \leq q} \int y_r d \mu \ \ \ \ \  \forall \mu \in \D(X).
\end{align*}
\end{definition}

When $y_0$ and $y_1$ are comonotonic, $\a_0 = 1$. In this case, $p^{0-monotone}(\mu)$ reduces to $p^{comonotone}(\mu)$. Thus, the 0-monotone policy can be viewed as generalizing the comonotone policy to models that do not have comonotonic $y_0$ and $y_1$.

If $q \leq \a_0$, then we can define the perturbed model with parameters
\begin{align*}
\left(\hat{q}, \hat{X}, \hat{\mu}_0, \hat{y}_0, \hat{y}_1 \right) = \left(\frac{q}{\a_0}, X, \mu_0, y_0, \a_0 y_1 + (1 - \a_0) y_0\right).
\end{align*}
By definition of $\a_0$, $\hat{y}_0$ and $\hat{y}_1$ are comonotonic, so the comonotone policy is well-defined in the perturbed model. Denote it by $\hat{p}^{comonotone}$. The 0-monotone policy and the comonotone policy of the perturbed model are identical up to payoff profiles:

\begin{lemma}\label{perturb_0}
Suppose $q \leq \a_0$. Given any $\mu \in \D(X) = \D(\hat{X})$, $r \in p^{0-monotone}(\mu)$ if and only if $\hat{r} = \frac{r}{\a_0} \in \hat{p}^{comonotone}(\mu)$. The payoff profile of $r$ equals that of $\hat{r}$ in the perturbed model.
\end{lemma}

\begin{proof}
Given $\mu$ and $r \in p^{0-monotone}(\mu)$, 
\begin{align*}
y_r = r y_1 + (1-r) y_0 = \frac{r}{\a_0} \left(\a_0 y_1 + (1 - \a_0) y_0\right) + \left(1 - \frac{r}{\a_0}\right) y_0 = \hat{r}\hat{y}_1 + \left(1 - \hat{r}\right)\hat{y}_0,
\end{align*}
which is the payoff profile, $\hat{y}_{\hat{r}}$, of $\hat{r}$ in the perturbed model. In the perturbed model, $\hat{r}$ is comonotone. Also, $\hat{r}$ is feasible under $\mu$ in the perturbed model because $\int \hat{r} d\mu = \int \frac{r}{\a_0} d\mu = \frac{\int r d\mu}{\a_0} \leq \frac{q}{\a_0} = \hat{q}$. The argument can be reversed. 
\end{proof}

\begin{corollary}
The 0-monotone policy is admissible and its worst-case value is
\begin{align*}
\max_{\mbox{\scriptsize 0-monotone rule } r,\ r \leq \a_0,\ \int r d\mu_0 \leq q} \int y_r d \mu_0.
\end{align*}
\end{corollary}

\begin{proof}
First, suppose $q \leq \a_0$. Given any population $\pi$, $(r^*, \s^*) \in \E(p^{0-monotone}, \pi)$ if and only if $(\hat{r}^*, \s^*) \in \E(\hat{p}^{comonotone}, \pi)$. So the 0-monotone policy is admissible and its worst-case value equals that of the comonotone policy in the perturbed model. By Theorem \ref{optimal}, the worst-case value of the comonotone policy in the perturbed model is
\begin{align*}
\max_{\hat{r} \in \hat{p}^{comonotone}(\hat{\mu}_0)} \int \hat{y}_{\hat{r}} d\hat{\mu}_0 	& = \max_{r \in p^{0-monotone}(\mu_0)} \int y_r d\mu_0\\
	& = \max_{\mbox{\scriptsize 0-monotone rule } r,\ r \leq \a_0,\ \int r d\mu_0 \leq q} \int y_r d \mu_0.
\end{align*}

Now suppose $q > \a_0$. If $\a_0 = 0$ then the 0-monotone policy is no treatment and the result is true. So assume $\a_0 > 0$. Consider an alternate version of the model, where all parameters are the same except the treatment supply is $q' = \a_0$. Let ${p^{0-monotone}}'(\mu)$ denote the 0-monotone policy in the alternate model. Since the feasibility constraint is not binding when $q > \a_0$, we have $p^{0-monotone}(\mu) = {p^{0-monotone}}'(\mu)$ for all $\mu$. Since ${p^{0-monotone}}'$ is admissible in the alternate model, $p^{0-monotone}$ is admissible. Moreover, their worst-case values coincide. Thus, the worst-case value of $p^{0-monotone}$ is
\begin{align*}
\max_{\mbox{\scriptsize 0-monotone rule } r,\ r \leq \a_0,\ \int r d\mu_0 \leq q'} \int y_r d \mu_0 	& = \max_{\mbox{\scriptsize 0-monotone rule } r,\ r \leq \a_0} \int y_r d \mu_0 \\
=	& \max_{\mbox{\scriptsize 0-monotone rule } r,\ r \leq \a_0,\ \int r d\mu_0 \leq q} \int y_r d \mu_0.
\end{align*}
\end{proof}

Let us now repeat the analysis with the roles of $y_0$ and $y_1$ swapped. Let $\a_1 \in [0, 1]$ be the smallest weighting such that $\a_1 y_1 + (1-\a_1)y_0$ is comonotonic with $y_1$. Fix an order $\geq_1$ over $X$ such that $\a_1 y_1 + (1-\a_1)y_0$ and $y_1$ are weakly increasing. Call a rule $1$-monotone if its payoff profile is weakly increasing with respect to $\geq_1$. 

\begin{definition}
Suppose $q \geq \a_1$. The 1-monotone policy $p^{1-monotone}$ satisfies
\begin{align*}
p^{1-monotone}(\mu) = \argmax_{\mbox{\scriptsize 1-monotone rule } r,\ r \geq \a_1,\ \int r d\mu \leq q} \int y_r d \mu \ \ \ \ \  \forall \mu \in \D(X).
\end{align*}
\end{definition}

When $y_0$ and $y_1$ are comonotonic, $\a_1 = 0$ and $\geq_1$ can be chosen so that both $y_0$ and $y_1$ are weakly increasing. In this case, $p^{1-monotone}(\mu)$ reduces to $p^{comonotone}(\mu)$. Thus, the 1-monotone policy is another way to generalize the comonotone policy to models that do not have comonotonic $y_0$ and $y_1$ but still satisfy $q \geq \a_1$.

If $q > \a_1$, then we can define the perturbed model with parameters
\begin{align*}
\left(\td{q}, \td{X}, \td{\mu}_0, \td{y}_0, \td{y}_1 \right) = \left(\frac{q - \a_1}{1 - \a_1}, X, \mu_0, \a_1 y_1 + (1 - \a_1) y_0, y_1\right).
\end{align*}
By definition of $\a_1$, $\td{y}_0$ and $\td{y}_1$ are comonotonic, so the comonotone policy is well-defined in the perturbed model. Denote it by $\td{p}^{comonotone}$. The 1-monotone policy and the comonotone policy of the perturbed model are identical up to payoff profiles: 

\begin{lemma}\label{perturb_1}
Suppose $q > \a_1$. Given any $\mu \in \D(X) = \D(\td{X})$, $r \in p^{1-monotone}(\mu)$ if and only if $\td{r} = \frac{r - \a_1}{1 - \a_1} \in \td{p}^{comonotone}(\mu)$. The payoff profile of $r$ equals that of $\td{r}$ in the perturbed model.
\end{lemma}

\begin{proof}
Given $\mu$ and $r \in p^{1-monotone}(\mu)$, 
\begin{align*}
y_r = r y_1 + (1-r) y_0 = \frac{r - \a_1}{1 - \a_1} y_1 + \frac{1 - r}{1 - \a_1}\left(\a_1 y_1 + (1 - \a_1) y_0\right) = \td{r}\td{y}_1 + \left(1 - \td{r}\right)\td{y}_0,
\end{align*}
which is the payoff profile, $\td{y}_{\td{r}}$, of $\td{r}$ in the perturbed model. In the perturbed model, $\td{r}$ is comonotone. Also, $\td{r}$ is feasible under $\mu$ in the perturbed model because $\int \td{r} d\mu = \int \frac{r - \a_1}{1 - \a_1} d\mu = \frac{\int r d\mu - \a_1}{1 - \a_1} \leq \frac{q - \a_1}{1 - \a_1} = \td{q}$. The argument can be reversed. 
\end{proof}

Using an argument similar to the one for the corollary to Lemma \ref{perturb_0}, we may conclude that

\begin{corollary}
Suppose $q \geq \a_1$. Then the 1-monotone policy is admissible and its worst-case value is
\begin{align*}
\max_{\mbox{\scriptsize 1-monotone rule } r,\ r \geq \a_1,\ \int r d\mu_0 \leq q} \int y_r d \mu_0.
\end{align*}
\end{corollary}

If $y_0$ and $y_1$ are comonotonic, then $\a_1 = 0 < 1 = \a_0$. However, if $y_0$ and $y_1$ are not comonotonic, then $0 \leq \a_0 \leq \a_1 \leq 1$. Suppose $y_0$ and $y_1$ are not comonotonic. If $q \leq \a_0$, then the uniform rule is a 0-monotone rule that is feasible under $\mu_0$. The corollary to Lemma \ref{perturb_0} then implies that the 0-monotone policy has a weakly higher worst-case value than the uniform policy. If $q \geq \a_0$, then $r \leq q$ for all $r \in p^{0-monotone}(\mu_0)$ and the uniform policy has a weakly higher worst-case value than the 0-monotone policy. If, furthermore, $q \geq \a_1$, then the uniform rule is a 1-monotone rule that is feasible under $\mu_0$. The corollary to Lemma \ref{perturb_1} then implies that the 1-monotone policy has a weakly higher worst-case value than the uniform policy.

The following proposition summarizes the findings above to provide a general lower bound on the maximum worst-case value when $y_0$ and $y_1$ are not comonotonic.

\begin{proposition}\label{general_lower_bound}
Suppose $y_0$ and $y_1$ are not comonotonic, so that $0 \leq \a_0 \leq \a_1 \leq 1$. If $q \leq \a_0$, then a lower bound on the maximum worst-case value is
\begin{align*}
\max_{\mbox{\scriptsize 0-monotone rule } r,\ r \leq \a_0,\ \int r d\mu_0 \leq q} \int y_r d \mu_0,
\end{align*}
which is the worst-case value of the 0-monotone policy. If $\a_0 \leq q \leq \a_1$, then a weakly better lower bound is
\begin{align*}
\int y_q d\mu_0,
\end{align*}
which is the worst-case value of the uniform policy. If $q \geq \a_1$, then an even better (weakly) lower bound is
\begin{align*}
\max_{\mbox{\scriptsize 1-monotone rule } r,\ r \geq \a_1,\ \int r d\mu_0 \leq q} \int y_r d \mu_0,
\end{align*}
which is the worst-case value of the 1-monotone policy.
\end{proposition}

Proposition \ref{counter_mon} below shows that all of the lower bounds in Proposition \ref{general_lower_bound} are tight.

\begin{definition}
The payoff profiles under no treatment and treatment are collinear but not comonotonic if there exists a negative slope $\b < 0$ such that $y_1(x') - y_1(x) = \b(y_0(x') - y_0(x))$ for all $x, x' \in X$ and $y_0$ is not constant.
\end{definition}

Suppose $y_0$ and $y_1$ are collinear but not comonotonic. Then the associated $\b$ is unique and $\frac{1}{1-\b}y_1 + \left(1 - \frac{1}{1-\b}\right) y_0$ is constant. Consequently, $\a_0 = \a_1 = \frac{1}{1-\b}$. 

\begin{proposition}\label{counter_mon}
Suppose $y_0$ and $y_1$ are collinear but not comonotonic, with negative slope $\b < 0$. If $q \leq \frac{1}{1-\b}$, then the 0-monotone policy is worst-case optimal. If $q = \frac{1}{1-\b}$, then the uniform policy is worst-case optimal. If $q \geq \frac{1}{1-\b}$, then the 1-monotone policy is worst-case optimal.
\end{proposition}

\begin{figure}[t]
  \centering
  \begin{subfigure}{.49\textwidth}
    \centering
    \scalebox{0.9}{%
 \executeiffilenewer{InkscapePics/0-collinear.svg}{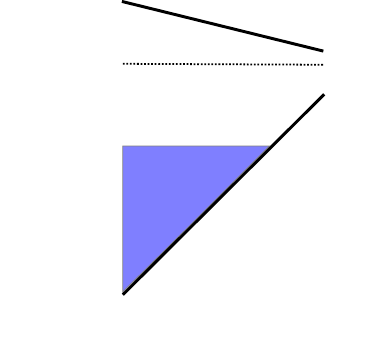}%
 {inkscape -z -D --file=InkscapePics/0-collinear.svg %
 --export-pdf=InkscapePics/0-collinear.pdf --export-latex}%
\begingroup%
  \makeatletter%
  \providecommand\color[2][]{%
    \errmessage{(Inkscape) Color is used for the text in Inkscape, but the package 'color.sty' is not loaded}%
    \renewcommand\color[2][]{}%
  }%
  \providecommand\transparent[1]{%
    \errmessage{(Inkscape) Transparency is used (non-zero) for the text in Inkscape, but the package 'transparent.sty' is not loaded}%
    \renewcommand\transparent[1]{}%
  }%
  \providecommand\rotatebox[2]{#2}%
  \newcommand*\fsize{\dimexpr\f@size pt\relax}%
  \newcommand*\lineheight[1]{\fontsize{\fsize}{#1\fsize}\selectfont}%
  \ifx\svgwidth\undefined%
    \setlength{\unitlength}{187.13196522bp}%
    \ifx\svgscale\undefined%
      \relax%
    \else%
      \setlength{\unitlength}{\unitlength * \real{\svgscale}}%
    \fi%
  \else%
    \setlength{\unitlength}{\svgwidth}%
  \fi%
  \global\let\svgwidth\undefined%
  \global\let\svgscale\undefined%
  \makeatother%
  \begin{picture}(1,0.88407356)%
    \lineheight{1}%
    \setlength\tabcolsep{0pt}%
    \put(0.0873976,0.40492664){\color[rgb]{0,0,0}\rotatebox{90}{\makebox(0,0)[lt]{\lineheight{1.25}\smash{\begin{tabular}[t]{l}Payoff\end{tabular}}}}}%
    \put(-0,0.04319273){\color[rgb]{0,0,0}\makebox(0,0)[lt]{\lineheight{1.25}\smash{\begin{tabular}[t]{l}Type:\end{tabular}}}}%
    \put(0.51617263,0.04410184){\color[rgb]{0,0,0}\makebox(0,0)[lt]{\lineheight{1.25}\smash{\begin{tabular}[t]{l}$X$\end{tabular}}}}%
    \put(0.88934165,0.73490221){\color[rgb]{0,0,0}\makebox(0,0)[lt]{\lineheight{1.25}\smash{\begin{tabular}[t]{l}$y_1$\end{tabular}}}}%
    \put(0.88975792,0.62442013){\color[rgb]{0,0,0}\makebox(0,0)[lt]{\lineheight{1.25}\smash{\begin{tabular}[t]{l}$y_0$\end{tabular}}}}%
    \put(0,0){\includegraphics[width=\unitlength,page=1]{0-collinear.pdf}}%
  \end{picture}%
\endgroup%
}
    \caption{}
    \label{fig: 0-collinear}
  \end{subfigure}
  \begin{subfigure}{.49\textwidth}
    \centering
    \scalebox{0.9}{%
 \executeiffilenewer{InkscapePics/1-collinear.svg}{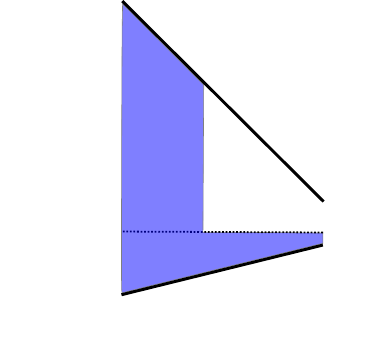}%
 {inkscape -z -D --file=InkscapePics/1-collinear.svg %
 --export-pdf=InkscapePics/1-collinear.pdf --export-latex}%
\begingroup%
  \makeatletter%
  \providecommand\color[2][]{%
    \errmessage{(Inkscape) Color is used for the text in Inkscape, but the package 'color.sty' is not loaded}%
    \renewcommand\color[2][]{}%
  }%
  \providecommand\transparent[1]{%
    \errmessage{(Inkscape) Transparency is used (non-zero) for the text in Inkscape, but the package 'transparent.sty' is not loaded}%
    \renewcommand\transparent[1]{}%
  }%
  \providecommand\rotatebox[2]{#2}%
  \newcommand*\fsize{\dimexpr\f@size pt\relax}%
  \newcommand*\lineheight[1]{\fontsize{\fsize}{#1\fsize}\selectfont}%
  \ifx\svgwidth\undefined%
    \setlength{\unitlength}{187.13196522bp}%
    \ifx\svgscale\undefined%
      \relax%
    \else%
      \setlength{\unitlength}{\unitlength * \real{\svgscale}}%
    \fi%
  \else%
    \setlength{\unitlength}{\svgwidth}%
  \fi%
  \global\let\svgwidth\undefined%
  \global\let\svgscale\undefined%
  \makeatother%
  \begin{picture}(1,0.88407356)%
    \lineheight{1}%
    \setlength\tabcolsep{0pt}%
    \put(0.0873976,0.40433309){\color[rgb]{0,0,0}\rotatebox{90}{\makebox(0,0)[lt]{\lineheight{1.25}\smash{\begin{tabular}[t]{l}Payoff\end{tabular}}}}}%
    \put(-0,0.04259918){\color[rgb]{0,0,0}\makebox(0,0)[lt]{\lineheight{1.25}\smash{\begin{tabular}[t]{l}Type:\end{tabular}}}}%
    \put(0.51617263,0.04350829){\color[rgb]{0,0,0}\makebox(0,0)[lt]{\lineheight{1.25}\smash{\begin{tabular}[t]{l}$X$\end{tabular}}}}%
    \put(0.88934165,0.34153747){\color[rgb]{0,0,0}\makebox(0,0)[lt]{\lineheight{1.25}\smash{\begin{tabular}[t]{l}$y_1$\end{tabular}}}}%
    \put(0.88975792,0.23105545){\color[rgb]{0,0,0}\makebox(0,0)[lt]{\lineheight{1.25}\smash{\begin{tabular}[t]{l}$y_0$\end{tabular}}}}%
    \put(0,0){\includegraphics[width=\unitlength,page=1]{1-collinear.pdf}}%
  \end{picture}%
\endgroup%
}
    \caption{}
    \label{fig: 1-collinear}
  \end{subfigure}
  \caption{Two targeted treatment problems in which $y_0$ and $y_1$ are collinear but not comonotonic. In each picture, the dashed line is the constant payoff profile $\frac{1}{1-\b}y_1 + \left(1 - \frac{1}{1-\b}\right) y_0$. In the left panel, $q < \frac{1}{1-\b}$ and the blue area represents the payoff gain over no treatment of a typical rule specified by the 0-monotone policy. In the right panel, $q > \frac{1}{1-\b}$ and the blue area represents the payoff gain over no treatment of a typical rule specified by the 1-monotone policy.} 
\end{figure}

Figure \ref{fig: 0-collinear} depicts the worst-case optimal 0-monotone policy when $y_0$ and $y_1$ are collinear but not comonotonic and $q < \frac{1}{1-\b}$. Figure \ref{fig: 1-collinear} depicts the worst-case optimal 1-monotone policy when $y_0$ and $y_1$ are collinear but not comonotonic and $q > \frac{1}{1-\b}$.

\begin{proof}
Suppose $y_0$ and $y_1$ are collinear but not comonotonic, with negative slope $\b < 0$.

First, suppose $q \leq \frac{1}{1-\b}$. Fix the order $\geq_0$ on the type space $X$. Let $\pi$ be a population consisting of subjects who find it too costly to increase their type but can lower their type for free.\footnote{To make the logic more transparent, we assume free type changes are allowed throughout this proof. The argument can be easily formalized by considering a sequence of populations in which the relevant type change costs $\e > 0$, and then taking the limit as $\e$ goes to zero.} Let $p$ be an admissible policy and $(r^*, \s^*) \in \E(p, \pi)$ with equilibrium type distribution $\mu^*$. Then $\mu^*$ is first-order stochastic dominated by $\mu_0$ and $y_{r^*}$ is weakly increasing over $\Supp(\mu^*)$.

Let $r'$ be a supply-exhausting rule under $\mu^*$ such that $y_{r'} = \max\{\ol{y}, y_0\}$ for some $\ol{y} \leq \frac{1}{1-\b}y_1 + \left(1 - \frac{1}{1-\b}\right) y_0$. Such a $\ol{y}$ exists because $q \leq \frac{1}{1-\b}$. Then, relative to $r^*$, $r'$ treats weakly more subjects and weakly favors treating lower types. Since lower types have larger treatment effects, $\int y_{r'} d\mu^* \geq \int y_{r^*} d\mu^*$.

Since $r'$ is 0-monotone, $r' \leq \frac{1}{1-\b} = \a_0$, and $r'$ is feasible under $\mu^*$, there exists an $r'' \in p^{0-monotone}(\mu^*)$ such that $\int y_{r'} d\mu^* \leq \int y_{r''}d\mu^*$. Let $r_0 \in p^{0-monotone}(\mu_0)$. By Lemma \ref{perturb_0}, $r''$ and $r_0$ are payoff equivalent to $\hat{r}'' \in \hat{p}^{comonotone}(\mu^*)$ and $\hat{r}_0 \in \hat{p}^{comonotone}(\mu_0)$, respectively. Lemma \ref{monotone} applied to the perturbed model then implies
\begin{align*}
V(p) 	& \leq \int y_{r^*} d\mu^* \leq \int y_{r'} d\mu^* = \int \hat{y}_{\hat{r}''} d\mu^* \leq \int \hat{y}_{\hat{r}_0} d\mu_0 = \int y_{r_0} d\mu_0\\
	& = \max_{\mbox{\scriptsize 0-monotone rule } r,\ r \leq \a_0,\ \int r d\mu_0 \leq q} \int y_r d \mu_0 = V(p^{0-monotone}).
\end{align*}
Thus, the 0-monotone policy is worst-case optimal.

In the special case when $q = \frac{1}{1-\b}$, $V(p^{0-monotone}) = \int y_q d\mu_0$, which is the worst-case value of the uniform and 1-monotone policies. So the uniform and 1-monotone policies are worst-case optimal when $q = \frac{1}{1-\b}$.

Finally, suppose $q > \frac{1}{1-\b}$. Fix the order $\geq_1$ on the type space $X$. The perturbed model of Lemma \ref{perturb_1} has weakly increasing treatment effects. This implies there exists an $r_0 \in p^{1-monotone}(\mu_0)$ and a type $\td{x}$ such that $r_0(x) = 1$ for all $x >_1 \td{x}$, $r_0(\td{x}) \in \left[\frac{1}{1-\b}, 1\right]$, and $r_0(x) = \frac{1}{1-\b}$ for all $x <_1 \td{x}$.

Define $X^+ = \{x\ \vert\ x >_1 \td{x}\}$ and $X^- = \{x\ \vert\ x \leq_1 \td{x}\}$. Consider a population $\pi$ in which every subject has some cost function $c$ with the following properties:
\begin{itemize}
  \item If $x >_1 x'$ and $x, x' \in X^+$, then $c(x, x') = 0$ and $c(x', x)$ is prohibitively high.
  \item If $x \in X^+$ and $x' \in X^-$, then $c(x, x')$ and $c(x', x)$ are both prohibitively high.
  \item If $x >_1 x'$ and $x, x' \in X^-$, then $c(x, x')$ is prohibitively high and $c(x', x) = 0$.
\end{itemize}

Let $p$ be an admissible policy and $(r^*, \s^*) \in \E(p, \pi)$ with equilibrium type distribution $\mu^*$. Then $\mu^*(X^+) = \mu_0(X^+)$ and $\mu^*(X^-) = \mu_0(X^-)$. Over $X^+$, $\mu_0$ first-order stochastic dominates $\mu^*$. Over $X^-$, $\mu^*$ first-order stochastic dominates $\mu_0$. Additionally, $y_{r^*}$ is weakly decreasing over $X^- \cap \Supp(\mu^*)$.

Beginning with $r^*$, move treatment from $X^-$ to $X^+$ while preserving the property that the payoff profile over $X^- \cap \Supp(\mu^*)$ is weakly decreasing. This is possible because $y_0$ is weakly decreasing. Keep going until no one in $X^-$ is treated or everyone in $X^+$ is treated, whichever happens first. Let $r'$ be the resulting rule. Since treatment effects in $X^+$ are greater than those in $X^-$, $\int y_{r^*} d\mu^* \leq \int y_{r'} d\mu^*$.

Suppose $r' = 0$ over $X^-$. Since $\mu_0$ first-order stochastic dominates $\mu^*$ over $X^+$, we have
\begin{align*}
V(p) 	& \leq \int y_{r^*} d\mu^* \leq \int y_{r'} d\mu^* = \int_{X^+} y_{r'} d\mu^* + \int_{X^-} y_0 d\mu^* \leq \int_{X^+} y_1 d\mu^* + \int_{X^-} y_0 d\mu^*\\
	&  \leq \int_{X^+} y_1 d\mu_0 + \int_{X^-} y_0 d\mu_0 \leq \int y_{r_0} d\mu_0 = \max_{\mbox{\scriptsize 1-monotone rule } r,\ r \geq \a_1,\ \int r d\mu_0 \leq q} \int y_r d \mu_0 \\
	& = V(p^{1-monotone}).
\end{align*}
Thus, the 1-monotone policy is worst-case optimal.

Otherwise, $r' = 1$ over $X^+$. Over $X^-$, define the rule $r_0^*$ as follows: $r_0^*(x) = \frac{1}{1-\b}$ for all $x <_1 \td{x}$ and $r_0^*(\td{x})$ satisfies
\begin{align*}
r_0^*(\td{x}) \mu^*(\td{x}) + \frac{1}{1-\b} \mu^*(X^- - \{\td{x}\}) + \mu^*(X^+) = q.
\end{align*}
By construction,
\begin{align*}
r_0(\td{x}) \mu_0(\td{x}) + \frac{1}{1-\b} \mu_0(X^- - \{\td{x}\}) + \mu_0(X^+) = q.
\end{align*}
Since $\mu^*(X^+) = \mu_0(X^+)$ and $\mu^*(X^-) = \mu_0(X^-)$, we have $r_0(\td{x}) \mu_0(\td{x}) - r_0^*(\td{x}) \mu^*(\td{x}) = \frac{1}{1-\b} (\mu_0(\td{x}) - \mu^*(\td{x}))$, which is equivalent to
\begin{align*}
r_0^*(\td{x}) = \frac{\mu_0(\td{x})}{\mu^*(\td{x})} r_0(\td{x}) + \left(1 -  \frac{\mu_0(\td{x})}{\mu^*(\td{x})}\right)\frac{1}{1-\b} \in \left[\frac{1}{1-\b}, r_0(\td{x})\right].
\end{align*}
Over $X^{-}$, $r_0^*$ is weakly increasing. Also, $\int_{X^-} r' d\mu^* = \int r' d\mu^* - \mu^*(X^+) \leq q - \mu^*(X^+) = \int_{X^-} r_0^* d\mu^*$. Recall that $y_{r'}$ is weakly decreasing over $X^- \cap \Supp(\mu^*)$. So, relative to $r_0^*$, $r'$ treats weakly fewer subjects and weakly favors treating lower types. Since lower types have smaller treatment effects, $\int_{X^-} y_{r'} d\mu^* \leq \int_{X^-} y_{r_0^*} d\mu^*$.

By construction,
\begin{align*}
\int_{X^-} y_{r_0^*} d\mu^* = 	& \left[r_0(\td{x})\mu_0(\td{x}) + \frac{1}{1-\b} (\mu^*(\td{x}) - \mu_0(\td{x}))\right] y_1 + \\
						& \left[\mu^*(\td{x}) - r_0(\td{x})\mu_0(\td{x}) - \frac{1}{1-\b} (\mu^*(\td{x}) - \mu_0(\td{x}))\right] y_0 +\\
						& \left[\frac{1}{1-\b} y_1 + \left(1 - \frac{1}{1-\b}\right) y_0\right] \mu^*(X^- - \{\td{x}\})\\
					=	& \left[r_0(\td{x}) y_1 + (1 - r_0(\td{x})) y_0\right] \mu_0(\td{x}) + \left[\frac{1}{1-\b} y_1 + \left(1 - \frac{1}{1-\b}\right) y_0\right] \mu_0(X^- - \{\td{x}\})\\
					=	& \int_{X^-} y_{r_0} d\mu_0.
\end{align*}
Combining this equality with the previous inequality, we have
\begin{align*}
V(p) 	& \leq \int y_{r^*} d\mu^* \leq \int y_{r'} d\mu^* = \int_{X^+} y_1 d\mu^* + \int_{X^-} y_{r'} d\mu^* \leq \int_{X^+} y_1 d\mu_0 + \int_{X^-} y_{r_0^*} d\mu^*\\
	& =  \int_{X^+} y_1 d\mu_0 + \int_{X^-} y_{r_0} d\mu_0 = \int y_{r_0} d\mu_0 = \max_{\mbox{\scriptsize 1-monotone rule } r,\ r \geq \a_1,\ \int r d\mu_0 \leq q} \int y_r d \mu_0\\
	& = V(p^{1-monotone}).
\end{align*}
Again, we may conclude the 1-monotone policy is worst-case optimal.

\end{proof}

\section{Conclusion}\label{conclusion}

We considered the problem of how to target treatment when subjects can change their types at some cost and the type-contingent payoffs under no treatment and treatment are comonotonic. In the case of fixed types---that is, when type-changing costs are prohibitive---the greedy policy is optimal. However, in many applications, it is plausible that types are not fixed. Theorem \ref{optimal} states that when the distribution of type-changing costs across the population of subjects is unknown, the comonotone policy is worst-case optimal. Now we have two competing policies. Which one should policymakers choose if they value worst-case performance but still view the case when types are fixed as the benchmark?

To address this question, we proceeded to show that the greedy policy, while optimal in the benchmark case, can have poor worst-case performance. Theorem \ref{greedy_worst_case} states that the greedy policy's worst-case performance guarantee is 0. By contrast, even though the comonotone policy is designed for optimal worst-case performance, it always performs well in the benchmark case of fixed types. Theorem \ref{prohibitive} states that the comonotone policy's benchmark-case performance guarantee is $\frac{3}{4}$.

Moreover, the comonotone policy is invariant with respect to the ex ante distribution of subject types. We discussed how this invariance property implies that the comonotone policy remains practical when real-life frictions are introduced, such as covariate shift and the need to estimate the parameters of the targeted treatment problem using a dataset drawn from past instances of the problem. This practicality, together with Theorems \ref{optimal}, \ref{greedy_worst_case}, and \ref{prohibitive}, provides a robust rationale for adopting the comonotone policy in targeted treatment problems when the payoff profiles under no treatment and treatment are comonotonic and types are changeable at some cost.

\section{Appendix}

\begin{proof}[Proof of Lemma \ref{monotone}.]
Let $\mu', \mu \in \D(X)$. Suppose $\mu'$ first-order stochastic dominates $\mu$. If $\mu' \neq \mu$, then it is possible to create a sequence of type distributions $\mu = \mu_1, \mu_2, \ldots \mu_N = \mu'$ such that for each $i = 2, 3, \ldots N$, $\mu_i$ step-dominates $\mu_{i-1}$. Thus, to prove the lemma, it suffices to assume $\mu'$ step-dominates $\mu$.

Let $x^*$ and $\e$ be as in the description of step-dominance. Let $r$ be a comonotone rule that is feasible under $\mu$. Let $r'$ be the rule satisfying $r'(x) = r(x)$ for all $x \in X - \{x^*+1\}$, and
\begin{align*}
r'(x^*+1)	& =
\begin{cases}
r(x^*+1)															& \mbox{\ \ if $r(x^*) \geq r(x^*+1)$}\\
\frac{\e}{\mu'(x^*+1)} r(x^*) + \frac{\mu(x^*+1)}{\mu'(x^*+1)} r(x^*+1)				& \mbox{\ \ if $r(x^*) < r(x^*+1)$}.
\end{cases}.
\end{align*}

Suppose $r(x^*) \geq r(x^*+1)$. Then $r'$ is comonotone since $r' = r$. Also, $r'$ is feasible under $\mu'$ since $\int r' d\mu' = \int r d\mu - r(x^*) \e + r(x^*+1) \e \leq \int r d\mu \leq q$. Lastly, the total payoff of $r'$ under $\mu'$ weakly exceeds that of $r$ under $\mu$ since $\int y_{r'} d\mu' - \int y_r d\mu = -y_r(x^*) \e + y_r(x^*+1) \e \geq 0$.

Suppose $r(x^*) < r(x^*+1)$. Then $r'(x^*+1) \in [r(x^*), r(x^*+1))$, which implies $r'$ is comonotone since $y_{r'}(x^*+1) \in [y_r(x^*), y_r(x^*+1))$. Also, $r'$ is feasible under $\mu'$ since $\int r' d\mu' = \int r d\mu - r(x^*) \e + r'(x^*+1)\mu'(x^*+1) - r(x^*+1) \mu(x^*+1) = \int r d\mu \leq q$.  Lastly, the total payoff of $r'$ under $\mu'$ weakly exceeds that of $r$ under $\mu$ since $\int y_{r'} d\mu' - \int y_r d\mu = -((1-r(x^*))y_0(x^*) + r(x^*) y_1(x^*)) \e + ((1-r(x^*))y_0(x^*+1) + r(x^*) y_1(x^*+1)) \e \geq 0$.
\end{proof}

\begin{lemma}\label{eq_existence}
Let $p$ be a policy. If $p$ is upper hemi-continuous and $p(\mu)$ is contractible and compact for all $\mu \in \D(X)$, then $\E(p, \pi) \neq \emptyset$ for all populations $\pi$.
\end{lemma}

\begin{proof}
Fix an $M > \max_{x, x' \in X} y_1(x') - y_0(x)$. Let $C^M$ denote the set of all cost functions satisfying $c(x, x') \leq M$ for all $x, x' \in X$. Given a cost function $c$, define $c^M$ to be the retraction of $c$ into $C^M$:
\begin{itemize}
  \item $c^M(x, x') = c(x, x')$ if $c(x, x') \leq M$,
  \item $c^M(x, x') = M$ if $c(x, x') > M$.
\end{itemize}
Given a population $\pi$, let $\pi^M$ be the population that results when every subject in $\pi$ has their cost function retracted into $C^M$. For all policies $p$, there is an obvious way to identify the equilibria of $p$ given $\pi$ and given $\pi^M$. Thus, it suffices to show that if $p$ is upper hemi-continuous and $p(\mu)$ is contractible and compact for all $\mu \in \D(X)$, then $\E(p, \pi) \neq \emptyset$ for all populations $\pi \in \D(X \times C^M)$.

Let $R$ denote the set of all rules. View $R$ as a compact, convex subset of $\R^{\vert X \vert}$ endowed with the Euclidean norm. Fix a population $\pi \in \D(X \times C^M)$ and let $\S_{\pi}$ denote the set of all strategy profiles. View $\S_{\pi}$ as a convex subset of $\D(X \times C^M \times X)$ endowed with the L\'evy--Prokhorov metric. Since all elements of $\S_{\pi}$ have the same marginal with respect to $X \times C^M$ and $X$ is finite, $\S_{\pi}$ is tight and closed. Therefore, by Prokhorov's Theorem, $\S_{\pi}$ is compact.

Let $p$ be upper hemi-continuous and $p(\mu)$ be contractible and compact for all $\mu \in \D(X)$. Given $r \in R$, let $BR_r = \{(x, c, x') \in X \times C \times X\ \vert\ y_r(x') - c(x, x') \geq y_r(x'') - c(x, x'')\ \forall x'' \in X\}$. Given strategy profile $\s$, let $\mu$ be the ex post type distribution generated by $\s$. Define the correspondence $\Phi : R \times \S_{\pi} \rightrightarrows R \times \S_{\pi}$ by
\begin{align*}
\Phi(r, \s) = \{(r', \s')\ \vert\ r' \in p(\mu),\ \s'(BR_r) = 1\}.
\end{align*}
Under the sup metric, $R \times \S_{\pi}$ is a compact metric space that is an absolute retract. It is straightforward to verify that $\Phi$ is upper hemi-continuous, and $\Phi(r, \s)$ is non-empty, contractible, and compact for all $(r, \s)$. By the Eilenberg--Montgomery fixed-point theorem, there exists an $(r^*, \s^*)$ such that $(r^*, \s^*) \in \Phi(r^*, \s^*)$. Let $\mu^*$ be the ex post type distribution generated by $\s^*$. By definition of $\Phi$, $r^* \in p(\mu^*)$ and $\s^*(BR_{r^*}) = 1$, which means $(r^*, \s^*) \in \E(p, \pi)$.
\end{proof}

\begin{proof}[Proof of Theorem \ref{optimal}.]

It suffices to show that the comonotone policy is admissible, its worst-case surplus is at least $S^{comonotone}$, and the worst-case surplus of any admissible policy is at most $S^{comonotone}$.

By Berge's maximum theorem, the comonotone policy is upper hemi-continuous. Since $p^{comonotone}(\mu)$ is convex and compact for all $\mu \in \D(X)$, the comonotone policy is admissible by Lemma \ref{eq_existence} .

Fix a population $\pi$ and let $(r^*, \s^*) \in \E(p^{comonotone}, \pi)$ with equilibrium type distribution $\mu^*$. Since $y_{r^*}$ is weakly increasing, it must be that $\s^*(\{(x, c, x') \in X \times C \times X\ \vert\ x' \geq x\}) = 1$. So $\mu^*$ first-order stochastic dominates $\mu_0$. By Lemma \ref{monotone},
\begin{align*}
	& \int y_{r^*} d\mu^* - \int y_0 d\mu_0\\
= 	& \max_{\mbox{\scriptsize comonotone rule } r, \int r d\mu^* \leq q} \int y_r d\mu^* - \int y_0 d\mu_0\\
\geq 	& \max_{\mbox{\scriptsize comonotone rule } r, \int r d\mu_0 \leq q} \int y_r d\mu_0 - \int y_0 d\mu_0\\
=	& S^{comonotone}.
\end{align*}
So the worst-case surplus of the comonotone policy is at least $S^{comonotone}$.

Next, let $p$ be an admissible policy. For each $k = 1, 2, \ldots $, fix a cost function $c_k$ satisfying $c_k(x, x') = 1/k$ if $x' < x$ and $c_k(x, x')$ is prohibitive if $x' > x$. Define the population $\pi_k$ satisfying $\pi_k(x, c_k) = \mu_0(x)$ for all $x \in X$.

Let $(r^*, \s^*) \in \E(p, \pi_k)$ with equilibrium type distribution $\mu^*$. Since no subject with cost function $c_k$ will increase their type, $\mu_0$ first-order stochastic dominates $\mu^*$. Suppose there is a pair $x' < x$ satisfying $y_{r^*}(x') > y_{r^*}(x) + 1/k$. By the triangle inequality, any subject is strictly better off changing to type $x'$ compared to $x$, which then implies $\mu^*(x) = 0$.

Create a new rule $r_k$ with the property that $r_k(x) = r^*(x)$ if $\mu^*(x) \neq 0$ and $y_{r_k}(x) = \max_{x' \leq x} y_{r^*}(x')$ if $\mu^*(x) = 0$. By construction, $r_k$ is almost a comonotone rule, in the sense that, for any pair $x' < x$, we have $y_{r_k}(x') \leq y_{r_k}(x) + 1/k$. Moreover, since $r_k$ coincides with $r^*$ over $\Supp(\mu^*)$, $r_k$ is feasible under $\mu^*$.

Now define a new rule $r_k^*$ as follows: For each $x$, set $r_k^*(x)$ to satisfy $y_{r_k^*}(x) = \min_{x' \geq x} y_{r_k}(x')$. Since $r_k^*(x) \leq r_k(x)$ for all $x$, $r_k^*$ is feasible under $\mu^*$. By construction, $r_k^*$ is comonotone, and
\begin{align}\label{r_k_bound}
\int y_{r_k} d\mu^* - \int y_{r_k^*} d\mu^* \leq \int \frac{1}{k} d \mu^* = 1/k.
\end{align}

Since $\mu_0$ first-order stochastic dominates $\mu^*$, Lemma \ref{monotone} implies
\begin{align*}
\int y_{r_k^*} d\mu^* - \int y_0 d\mu_0 \leq S^{comonotone}.
\end{align*}
Inequality \eqref{r_k_bound} then implies $\int y_{r_k} d \mu^* - \int y_0 d\mu_0 \leq S^{comonotone} + 1/k$. We now have
\begin{align*}
		& \inf_{\mbox{\scriptsize population } \pi,\ (r^*, \s^*) \in \E(p, \pi)} \int y_{r^*} d \mu^* - \int y_0 d\mu_0\\
\leq		& \liminf_{k \rightarrow \infty} \inf_{(r^*, \s^*) \in \E(p, \pi_k)} \int y_{r^*} d \mu^* - \int y_0 d\mu_0\\
=		& \liminf_{k \rightarrow \infty} \inf_{(r^*, \s^*) \in \E(p, \pi_k)} \int y_{r_k} d \mu^* - \int y_0 d\mu_0\\
\leq		& \lim_{k \rightarrow \infty} S^{comonotone} + 1/k\\
=		&\ S^{comonotone}.
\end{align*}
Thus, the worst-case surplus of any admissible policy $p$ is at most $S^{comonotone}$, and the theorem is proved.
\end{proof}

\begin{proof}[Proof of Theorem \ref{prohibitive}]
The theorem is obviously true when $q = 1$. So assume $q \in (0, 1)$. The tightness result has already been proved. To prove the lower bound result, it suffices to construct a feasible comonotone rule $r$ satisfying $\frac{\int r \d d\mu_0}{S^{greedy}} \geq \p(q)$.

Consider the following family of rules, parameterized by $\g \geq 0$:
\begin{align*}
r^{\g}(x) = \left(1 - \frac{\g}{\d(x)}\right)^+  \ \ \ \ \  \forall x \in X.
\end{align*}
By design, 
\begin{align*}
y_{r^{\g}} = \max\{y_0, y_1 - \g\},
\end{align*}
which is weakly increasing. Therefore, $r^{\g}$ is comonotone. Since $\int r^0 d\mu_0 = 1$ and $\lim_{\g \rightarrow \infty} \int r^{\g} d\mu_0 = 0$, there exists a (unique) $\g^* > 0$ such that $\int r^{\g^*} d\mu_0 = q$. By definition, $r^{\g^*}$ is feasible.

Fix an $r^{greedy} \in \argmax_{\mbox{\scriptsize greedy rule } r, \int r d\mu_0 \leq q} \int r \d d\mu_0$. Then $(1 - r^{greedy}) \mu_0$ is a measure on $X$ with total mass $1 - q$. It is the type distribution of those not treated under $r^{greedy}$. Let $\ell = \int r^{\g^*} d((1 - r^{greedy}) \mu_0)$.

Over the domain $Supp(r^{\g^*}\mu_0)$, $\d = \frac{\g^*}{1 - r^{\g^*}}$, which is a convex function of $r^{\g^*}$. Since $r^{greedy}$ targets those types with the largest gains from treatment, it must be that $Supp(r^{greedy} \mu_0) \subset Supp(r^{\g^*} \mu_0)$. By Jensen's inequality, we have
\begin{align}\label{greedy_bound_formal}
	&\ S^{greedy} = \int r^{greedy} \d d\mu_0 = \int \d d(r^{greedy} \mu_0) =\int_{Supp(r^{greedy} \mu_0)} \d d(r^{greedy} \mu_0)\notag \\
=	&\ q \int_{Supp(r^{greedy} \mu_0)} \frac{\g^*}{1 - r^{\g^*}}d \left(\frac{r^{greedy} \mu_0}{q}\right) \geq q\ \frac{\g^*}{1 - \int_{Supp(r^{greedy} \mu_0)} r^{\g^*} d \left(\frac{r^{greedy} \mu_0}{q}\right)}\notag \\
= 	&\ q\ \frac{\g^*}{1 - \int r^{\g^*} d \left(\frac{r^{greedy} \mu_0}{q}\right)} = q\ \frac{\g^*}{1 - \frac{q-\ell}{q}} = \frac{q^2 \g^*}{\ell}.
\end{align}

We can express $\int r^{\g^*}\d d\mu_0$ as the sum $\int r^{\g^*} \d d(r^{greedy}\mu_0) + \int r^{\g^*} \d d((1 - r^{greedy})\mu_0)$. For the first summand, we have 
\begin{align}\label{mon_bound_1}
\int r^{\g^*} \d d(r^{greedy}\mu_0) = \int_{Supp(r^{greedy} \mu_0)} (\d - \g^*) d(r^{greedy}\mu_0) = S^{greedy} - \g^* q.
\end{align}
Let us now bound the second summand from below.

Over the domain $Supp(r^{\g^*} \mu_0)$, $\d - \g^* = \frac{\g^* r^{\g^*}}{1 - r^{\g^*}}$, which is a convex function of $r^{\g^*}$. By Jensen's inequality, 
\begin{align}\label{mon_bound_2}
	& \int r^{\g^*} \d d((1 - r^{greedy})\mu_0) = \int_{Supp(r^{\g^*} \mu_0)} r^{\g^*} \d d((1 - r^{greedy})\mu_0)\notag \\
= 	& \int_{Supp(r^{\g^*} \mu_0)} (\d - \g^*) d((1 - r^{greedy})\mu_0) = \int_{Supp(r^{\g^*} \mu_0)} \frac{\g^* r^{\g^*}}{1 - r^{\g^*}} d((1 - r^{greedy})\mu_0)\notag \\
=	& \int \frac{\g^* r^{\g^*}}{1 - r^{\g^*}} d((1 - r^{greedy})\mu_0) = (1-q) \int \frac{\g^* r^{\g^*}}{1 - r^{\g^*}} d\left(\frac{(1 - r^{greedy})\mu_0}{1-q}\right)\notag \\
\geq	& (1-q) \frac{\g^* \int r^{\g^*}d\left(\frac{(1 - r^{greedy})\mu_0}{1-q}\right)}{1 - \int r^{\g^*} d\left(\frac{(1 - r^{greedy})\mu_0}{1-q}\right)} = \frac{\g^* \ell}{1 - \frac{\ell}{1-q}}.
\end{align}

Feasibility of the comonotone rule $r^{\g^*}$, \eqref{mon_bound_1}, and \eqref{mon_bound_2} imply
\begin{align*}
\frac{S^{comonotone}}{S^{greedy}} \geq \frac{\int r^{\g^*} \d d\mu_0}{S^{greedy}} \geq \frac{S^{greedy} - \g^* q + \frac{\ell \g^*}{1 - \frac{\ell}{1-q}}}{S^{greedy}} = 1 - \g^* \frac{q - \frac{\ell}{1 - \frac{\ell}{1-q}}}{S^{greedy}}.
\end{align*}
Since $S^{comonotone} \leq S^{greedy}$, the value $\ell$ has to satisfy $q - \frac{\ell}{1 - \frac{\ell}{1-q}} \geq 0$. In this case, by \eqref{greedy_bound_formal}, dividing by $S^{greedy}$ yields a weakly smaller value than dividing by $\frac{q^2 \g^*}{\ell}$. This observation combined with the fact that $\ell = \int r^{\g^*} d((1 - r^{greedy}) \mu_0) \in [0, 1-q]$ implies
\begin{align*}
\frac{S^{comonotone}}{S^{greedy}} \geq 1 - \g^* \frac{q - \frac{\ell}{1 - \frac{\ell}{1-q}}}{\frac{q^2 \g^*}{\ell}} = 1 - \frac{\ell}{q} \cdot \frac{1-q-\frac{\ell}{q}}{1-q-\ell} \geq 1 - \max_{z \in [0, 1-q]} g(z), 
\end{align*}
where $g(z) = \frac{z}{q} \cdot \frac{1-q-\frac{z}{q}}{1-q-z}$.

Since $g(0) = 0$, $g(1-q) = -\infty$, and $g(z) > 0$ for some $z \in [0, 1-q]$, the maximum of $g$ over $[0, 1-q]$ is found by solving $g'(z) = 0$. The derivative of $g$ with respect to $z$ is
\begin{align*}
\frac{q(1-q) - z}{q^2(1-q-z)} - \frac{z(1-q)^2}{q^2(1-q-z)^2}.
\end{align*}
Setting it equal to zero, multiplying both sides by $q^2(1-q-z)^2$, and collecting like terms yields the quadratic equation
\begin{align*}
z^2 - 2(1-q) z + q(1-q)^2 = 0.
\end{align*}
The two solutions are $(1-q) \pm \sqrt{(1-q)^3}$. Thus, $g$ is maximized over $[0, 1-q]$ at $(1-q) - \sqrt{(1-q)^3}$. At the end of Section \ref{prohibitive_proof}, we showed that $1 - g((1-q) - \sqrt{(1-q)^3}) = 1 - \left(\frac{\sqrt{1-q}}{1+\sqrt{1-q}}\right)^2 = \p(q)$. This proves $\frac{S^{comonotone}}{S^{greedy}} \geq \p(q)$.
\end{proof}

\bibliographystyle{econ}
\bibliography{References}

\end{document}